\documentclass[journal,twoside]{IEEEtran}

\usepackage[T1]{fontenc}
\usepackage[switch]{lineno}

\usepackage{graphicx}
\usepackage{float}
\usepackage[english]{babel}
\usepackage{color}
\usepackage{calc}
\usepackage{amsmath}
\usepackage{amssymb}
\usepackage{array}
\usepackage{cite}
\usepackage{url}
\usepackage{xcolor}
\usepackage{siunitx}

\graphicspath{{figures/}{./}}

\definecolor{darkgreen}{RGB}{10,100,20}

\makeatletter
\newcommand{\thickhline}{\noalign {\ifnum 0=`}\fi \hrule height 1pt
    \futurelet \reserved@a \@xhline
}
\newcolumntype{"}{@{\hskip\tabcolsep\vrule width 1pt\hskip\tabcolsep}}
\makeatother

\usepackage{TUSON}

\makeatletter
\let\TUSON@abstract\abstract \let\endTUSON@abstract\endabstract
\renewenvironment{abstract}{\let\llap\@gobble\TUSON@abstract}{\endTUSON@abstract}
\let\TUSON@keywords\keywords \let\endTUSON@keywords\endkeywords
\renewenvironment{keywords}{\let\llap\@gobble\TUSON@keywords}{\endTUSON@keywords}
\makeatother

\newenvironment{narrowfig}{\begin{figure}[!t]}{\end{figure}}
\newenvironment{widefig}{\begin{figure*}[!t]}{\end{figure*}}
\newenvironment{fullpagefig}{\begin{figure*}[!p]}{\end{figure*}}
\newcommand{\figw}[1]{\linewidth}

\addto\captionsenglish{}

\newcommand{\figref}[1]{Fig.~\ref{#1}}
\newcommand{\suppfigref}[1]{Supplementary Fig.~#1}
\newcommand{\Figref}[1]{Figure~\ref{#1}}
\newcommand{\eqnref}[1]{\eqref{#1}}
\newcommand{\Eqnref}[1]{Equation~\eqref{#1}}

\title{Arbitrary Wave Compounding for 4D Transcranial Functional Ultrasound Imaging}

\author{Hatim Belgharbi,~\IEEEmembership{Member,~IEEE,}
Rebecca M. Jones-Sinnott, Francisco Santibanez,
Paul A. Dayton,~\IEEEmembership{Fellow,~IEEE,}
and Gianmarco F. Pinton,~\IEEEmembership{Member,~IEEE}\thanks{This work has been submitted to the IEEE for possible publication. Copyright may be transferred without notice, after which this version may no longer be accessible.}\thanks{This work was supported by the National Institutes of Health under
Grant R01-EB036295 and Grant R01-EB037345, and by the Raynor Cerebellum
Project.}\thanks{The authors are with the Lampe Joint Department of Biomedical Engineering,
University of North Carolina at Chapel Hill and North Carolina State University,
Chapel Hill, NC 27599 USA.}\thanks{Corresponding author: Gianmarco Pinton (e-mail: gia@email.unc.edu).}}

\IEEEaftertitletext{\GA{Slide12.PNG}\Abstract{\begin{abstract}
Non-invasive 4D transcranial functional ultrasound imaging is limited by the sensitivity
penalty the skull imposes in both transmission and reception. Plane-wave
compounding is the default transmit for 3D ultrafast imaging because it is simple and
covers a large field of view, but a plane wave conforms poorly to the skull, and
regions of high incidence angle suffer severe signal loss. A transmit pattern that
better conforms to the skull would deliver a more coherent wavefront into the
brain, but it has no closed-form geometric delay law and therefore cannot be used
in a standard delay-and-sum (DAS) beamformer. We propose a DAS framework in which
the transmit time of flight is replaced by a table $T(\mathbf{r})$ computed by
forward-simulating the transmit pattern through the medium model. Every transmit
pattern (focused, diverging, encoded, or arbitrary) reduces
to one DAS expression that differs only in $T(\mathbf{r})$, leaving the receive
sum, apodization, and compounding logic of existing 3D pipelines unchanged. We
instantiate $T(\mathbf{r})$ with a one-way angular spectrum simulator on a
1024-element matrix array. In a non-invasive \textit{in vivo} transcranial mouse
acquisition, a partially focused transmit beamformed with the simulated
$T(\mathbf{r})$ raises power-Doppler vessel signal-to-noise ratio (SNR) by about 2 to 2.5 dB over plane wave and
better resolves cortical and subcortical vasculature. The framework makes the
optimal transmit pattern an empirical choice rather than one constrained by
delay-law availability, enabling complex wavefronts that conform to the skull for
more coherent transmission into the brain.
\hblne
\end{abstract}}
\vspace{1\baselineskip}\vspace*{-1pt}
}

\begin{document}

\maketitle

\Highlights[1]{Replacing the transmit time of flight with a forward-simulated lookup table reduces any transmit pattern, including those with no closed-form delay law, to a single delay-and-sum expression.}

\Highlights[2]{In a non-invasive transcranial mouse acquisition, a partial focus raises power-Doppler vessel SNR by about 2 to 2.5 dB over plane wave and better resolves cortical and subcortical vessels.}

\Highlights[3]{The framework enables complex wavefronts, the natural progression to an optimal wavefront that minimizes the angle of incidence on the skull for non-invasive 4D transcranial functional ultrasound.}


\PrintHighlights

\section{Introduction}
\label{sec:intro}

Non-invasive 4D transcranial functional ultrasound imaging combines two demanding
regimes in modern ultrasound: ultrafast volumetric ultrasound
imaging and transcranial imaging. Ultrafast volumetric
ultrasound is used for both functional ultrasound imaging 
(fUSI)~\cite{mace2011functional,deffieux2018functional} and
3D ultrasound microvascular imaging~\cite{errico2015ultrafast,Heiles2022-3DULM,
chavignon20213d,demeulenaere2022vivo}, commonly 
referred to as ultrasound localization microscopy (ULM)
or super-resolution ultrasound imaging. Ultrafast ultrasound uses plane- or diverging-wave transmits, coherently compounded across steering angles. Each firing insonifies a wide field of view, enabling high frame rates but providing less localized transmit selectivity than focused transmits. Although coherent compounding recovers resolution and contrast, plane-wave compounding generally retains a broader effective transmit point-spread function (PSF) and greater off-axis illumination than conventional focused-transmit imaging. The addition of the skull adds challenges related to wave aberration and reverberation
~\cite{Soulioti2024-PhaseAbRev,Pinton2009-Fullwave}, further degrading the
coherence of the wavefront inside the skull and, with it, the
effective coherent gain measured from the brain microvasculature and the 
quality of the received echoes. Ultrafast volumetric ultrasound
imaging and ultrasound
microvascular imaging in rodents and primates have been demonstrated
through thinned or removed
skull~\cite{mace2011functional,rabut20194d,Brunner2020vfUS,Bertolo2023fUS},
through partial craniotomies~\cite{sieu2015mobile,bergel2018hippocampal,renaudin2022fulm,lowerison2022agingmice,dizeux2019behaving,blaize2020visual}, and non-invasively with contrast
agents~\cite{errico2015ultrafast,demeulenaere2022vivo}, but the
non-invasive 3D regime remains constrained by the
sensitivity penalty that the skull and plane-wave acquisition jointly
impose.

Compounding more plane waves does not resolve this. The number of angles a
sequence can afford is bounded on two sides: the acquisition bandwidth of the
system caps the pulse-repetition frequency (PRF), so extra angles cannot simply be
bought with a faster PRF, and at a fixed PRF every additional angle lowers the
volume rate, which lowers our ability to resolve fast physiological responses. Plane-wave
compounding (PWC) is the default 3D ultrafast transmit scheme for
a few reasons: 1. it provides a homogeneous field of view, 2. its transmit time-of-flight (TOF) admits a
closed-form geometric delay law~\cite{montaldo2009coherent}, and 3. the resulting
delay-and-sum (DAS) beamformer is trivial to
implement. In a uniform medium, this technique performs adequately, but in the
presence of the skull, other options should be considered. 
The skull is a curved acoustic
interface, and a plane wave intersecting it at a high angle of
incidence suffers drastic signal loss through reflection and
refractive defocusing of the transmit pulse. The wavefront entering
the brain is then non-uniformly attenuated across the field of view,
with the regions of the highest angle of incidence receiving the least
coherent gain. A transmit pattern whose wavefront better conforms to
the local skull geometry delivers more coherent
pressure into the imaging region. The same wavefront, however, has
no closed-form geometric description after diffraction through the
aperture and distortion through the skull, and therefore cannot be
used in a standard DAS beamformer. The same blocker applies to every
transmit pattern more elaborate than a plane wave or a single virtual
source: orthogonal plane waves (OPW) on row-column-addressed (RCA)
probes~\cite{Sauvage2018-RCA,Flesch2017-4DOPW}, diverging waves from
sparse 2D arrays~\cite{Roux2018-sparse,Ramalli2022-SparseArrays},
Hadamard-encoded multi-plane-wave
sequences~\cite{rabut20194d,Gong2017-HadamardCEUS}, multifocus
transmits~\cite{Espindola2018-AdaptiveMultifocus}, and arbitrary
transmit schemes designed for specific apertures. Each scheme carries its own
bespoke geometric TOF formula, and each is constrained to the
regimes in which that formula approximates the true transmit
wavefront.

\paragraph{The transmit time-of-flight is the only emission-specific term in
DAS} Behind the proliferation of emission-specific delay laws lies a
shared structure. For every scheme cited above, the receive beamformer
is a DAS sum of apodized, time-shifted samples. The only
emission-specific quantity is the \emph{transmit} time-of-flight
$\tau_{tx}(\mathbf{r})$, the time at which the transmitted wavefront,
summed coherently across the transmit aperture, illuminates voxel
$\mathbf{r}$. Different schemes derive $\tau_{tx}(\mathbf{r})$ from
different closed-form geometric arguments: an ideal infinite plane
wave for PWC, a single virtual point source for diverging-wave or
focused-wave compounding, a row-orthogonal pair of plane waves for
orthogonal planewave. In every case, the underlying derivation rests on the same
physical assumption: that the emitted field at voxel $\mathbf{r}$ can
be predicted from straight-line propagation from one or more virtual
sources, neglecting diffraction, edge waves, element directivity, and
refraction.

\paragraph{Diffraction and skull aberration jointly break the
geometric model} The geometric assumption is exact only for an
infinite, continuous, unapodized aperture emitting an idealized
wavefront in a homogeneous medium. 3D transcranial imaging
departs from this idealization in two ways that compound. First,
finite apertures driven by non-trivial delay patterns emit
wavefronts with substantial diffractive structure: partial focusing
produces converging-then-diverging fields with amplitude minima and
lateral side-lobes that no plane-wave or virtual-source delay law
captures. Multifocus transmits superpose multiple focal regions
whose coherent envelope has no closed-form
description~\cite{Espindola2018-AdaptiveMultifocus}. RCAs emit
fields whose elongated-electrode extent produces edge-wave artifacts
inconsistent with the plane-wave
delay~\cite{Bouzari2019-RCAimaging,Sauvage2018-RCA}. Second, the
skull aberrates and reverberates the transmit pulse, and the
distortion it imposes on a non-trivial wavefront cannot be inverted
by any closed-form
correction~\cite{Soulioti2024-PhaseAbRev,Pinton2009-Fullwave}. The
two effects reinforce each other: the curved skull surface
preferentially attenuates wavefront components arriving at high
angles of incidence, so the transmit whose wavefront better conforms
to the local skull geometry is also the transmit with the most
diffractive structure, and therefore the one whose TOF the geometric
model cannot describe. The mismatch between the assumed geometric
wavefront and the actual coherent transmit field manifests as a
transmit-leg phase error in the DAS sum. This phase error suppresses
coherent gain, broadens the PSF, elevates
side-lobe levels, and reduces contrast-to-noise ratio (CNR),
irrespective of how aggressively the receive aperture is apodized or
coherence-weighted~\cite{HansenShearer2024-RCA-CBF}. The practical
consequence for non-invasive 4D transcranial functional ultrasound is that
plane-wave compounding wins on a uniform phantom and loses through
the skull to transmit schemes that better conform to its geometry, but those
transmit schemes are exactly the ones a standard DAS beamformer cannot use.

\paragraph{Prior approaches to the geometric-TOF problem} The inadequacy of
straight-ray TOF in DAS beamforming has been recognized in two adjacent
subfields. In aberration correction, refraction through a heterogeneous
speed-of-sound (SoS) map $c(\mathbf{r})$ has been incorporated into DAS by
replacing geometric delays with eikonal-derived
first-arrival times~\cite{Ali2022-DistAbCorrTomographicSoS,
Stahli2020-ForwardModel,Jiang2023-RayTransCranial}, with the SoS map itself
estimated from pulse-echo data via tomographic
inversion~\cite{Jaeger2015-CUTE,Ali2023-LaterallyVarying} or coherence-based
optimization~\cite{Ali2024-CoherenceSoS,Hyun2023-DifferentiableBF}. More
recently, fully differentiable beamformers built around forward simulation
have been used to jointly estimate $c(\mathbf{r})$ and reconstruct the image,
either by inverting a wavefield-correlation (reverse-time-migration)
imaging condition~\cite{Schwab2018-FourierSplitStep,Ali2021-FourierSA,
Zhuang2026-WFCautofocus,Simson2026-Autofocus} or by treating DAS as a
differentiable layer in a gradient-descent
loop~\cite{Hyun2023-DifferentiableBF}. In the simulator literature, full-wave
solvers~\cite{Pinton2009-Fullwave,Pinton2021-Fullwave2,treeby2010kwave,
Stanziola2023-jWave,Cueto2022-Stride} now make per-transmit forward
simulation tractable, and Pinton et al.~\cite{Soulioti2024-PhaseAbRev} have
quantified, via full-wave-simulated channel data driven through DAS, that
transmit-leg phase error dominates image degradation across a wide range of
imaging regimes.

These efforts converge on the same diagnosis we make here: in modern coherent
imaging, the limiting factor is not the receive beamformer but the geometric
model of the transmit wavefront. They differ, however, in their use of this
insight. Aberration-correction methods focus on \emph{estimating}
$c(\mathbf{r})$ from clinical data and apply a refraction-corrected TOF
during a single B-mode reconstruction. Wavefield-correlation methods replace
DAS itself with a migration imaging condition that propagates and correlates
full complex wavefields on both transmit and receive~\cite{Ali2021-FourierSA,
Zhuang2026-WFCautofocus}. Neither line of work addresses the central
methodological question of 3D ultrafast: how to unify the proliferation of
transmit schemes (focused, diverging, plane, OPW, Hadamard-encoded, sparse
synthetic-aperture)
under a single beamformer that retains the DAS architecture of existing
ultrafast pipelines.

\paragraph{This work} We propose replacing the transmit TOF
$\tau_{tx}(\mathbf{r})$ in DAS with values obtained from a
precomputed field $T(\mathbf{r})$, the transmit arrival time calculated by forward simulating
the actual transmit pattern through the medium model. The simulation
engine is unconstrained (an eikonal solver, k-Wave, Fullwave, j-Wave,
Stride, or an angular-spectrum simulator may all be used) and
recovers, depending on the chosen engine, refraction, diffraction,
edge waves, element coupling, and (when included) nonlinear and
absorbing effects. Every transmit pattern, including ones for which no
closed-form $\tau_{tx}$ exists, reduces to a single DAS expression
that differs only in $T(\mathbf{r})$. Because the receive sum,
apodization, radio-frequency (RF) interpolation, and compounding logic are unchanged,
the method is a drop-in retrofit for existing 3D ultrafast pipelines
rather than an architectural replacement, and is computationally
modest at beamforming time: one $T(\mathbf{r})$ per transmit pattern,
precomputed once and reused across every coherent frame.

The contributions of this work are as follows. (i)~A unified DAS formulation of
arbitrary-wave compounding for 3D imaging, in which every transmit scheme appears
as a choice of $T(\mathbf{r})$, including the cases for which no closed-form
geometric delay law exists. (ii)~A concrete instantiation of $T(\mathbf{r})$ via
a GPU-accelerated one-way angular-spectrum (ASM) simulator, with first-arrival
extraction by envelope-peak detection and a controlled treatment of the
illuminated region. (iii)~An experimental demonstration using a 1024-element matrix
array where the optimal transmit pattern is application-dependent: on a uniform
agar phantom, a focused
transmit is marginally highest and plane wave the most uniform, and through a
resin-printed mouse skull over an agar lesion, a partially focused transmit
beamformed with simulated $T(\mathbf{r})$ improves CNR over the plane-wave
baseline. (iv)~A non-invasive in vivo mouse transcranial acquisition that
confirms the same ordering on power Doppler vessel intensities, establishing
that a simple ASM-based instantiation is sufficient to recover the partial-focus
advantage through the skull.

The remainder of the paper is organized as follows.
Section~\ref{sec:beamforming} presents the unified DAS formulation and
identifies $T(\mathbf{r})$ as the single substitution that separates the
proposed method from a standard implementation. 
Section~\ref{sec:methods} describes the imaging experiments. Section~\ref{sec:simulation}
specifies the forward-simulation engine we use to produce $T(\mathbf{r})$. Results and a
discussion of computational trade-offs follow.

\section{Beamforming Formulation}
\label{sec:beamforming}

\subsection{Delay-and-Sum with Coherent Compounding}
\label{ssec:general-das}

Consider a coherent acquisition consisting of $N_{tx}$ transmit events,
indexed by $n = 1, \dots, N_{tx}$, in which the same volumetric region is
insonified by $N_{tx}$ different transmit patterns. Each transmit pattern $n$ is
specified by a set
$\{(\mathbf{r}^{(n)}_{tx,j},\, t^{(n)}_j,\, w^{(n)}_j)\}_{j \in
\mathcal{A}_{tx}^{(n)}}$, where, for each fired element index $j$,
$\mathbf{r}^{(n)}_{tx,j}$ is the element position, $t^{(n)}_j$ is the
transmit delay applied to that element, and $w^{(n)}_j$ is its transmit
apodization weight, and where $\mathcal{A}_{tx}^{(n)}$ is the set of
fired-element indices that constitute the transmit aperture for emission
pattern~$n$. After the $n$\textsuperscript{th} transmit,
the array records RF signals
$\mathrm{RF}^{(n)}_i(t)$ on each receive channel $i$ at position
$\mathbf{r}_i$.

For an image voxel at position $\mathbf{r} = (x, y, z)$, the compounded DAS
estimate (\textit{s}) of the coherent pressure at $\mathbf{r}$ is
\begin{equation}
  s(\mathbf{r}) \;=\;
  \sum_{n=1}^{N_{tx}}
  \;\;\;\;
  \sum_{i \in \mathcal{A}_{rx}^{(n)}(\mathbf{r})}
  a_i^{(n)}(\mathbf{r}) \,
  \mathrm{RF}^{(n)}_i\!\!\left(
    \tau_{tx}^{(n)}(\mathbf{r}) + \tau_{rx}(\mathbf{r}, \mathbf{r}_i)
  \right),
  \label{eq:das-general}
\end{equation}
where $a_i^{(n)}(\mathbf{r})$ is the receive apodization for transmit~$n$ and
$\mathcal{A}_{rx}^{(n)}(\mathbf{r})$ is the receive aperture, i.e.\ the index
set of channels summed for voxel~$\mathbf{r}$ in that
transmit~\cite{Perrot2021-DAS}. The argument of $\mathrm{RF}^{(n)}_i$ is the
round-trip travel time, decomposed into a transmit leg
$\tau_{tx}^{(n)}(\mathbf{r})$ (transmit aperture~$\rightarrow$~voxel) and a
receive leg $\tau_{rx}(\mathbf{r}, \mathbf{r}_i)$ (voxel~$\rightarrow$
element). \Figref{fig:tof-beamforming} illustrates the medium model,
the forward-simulated transmit field, and the transmit and receive
time-of-flight legs in three dimensions. In a homogeneous medium with speed of sound $c$, the receive leg
is the straight-line propagation time
\begin{equation}
  \tau_{rx}(\mathbf{r}, \mathbf{r}_i)
    \;=\; \frac{\lVert \mathbf{r} - \mathbf{r}_i \rVert}{c},
  \label{eq:tau-rx}
\end{equation}
with $\lVert\cdot\rVert$ the Euclidean norm in $\mathbb{R}^3$.\footnote{A
heterogeneous-medium generalization in which $\tau_{rx}$ is also obtained
from a forward simulation is discussed in
Section~\ref{sec:discussion}. In the main development we retain the
homogeneous receive model, as has been standard practice in 3D ultrafast
beamforming.}

\Eqnref{eq:das-general} separates the transmit pattern from every
other element of the beamformer: the only $n$-dependent quantities are the
transmit TOF $\tau_{tx}^{(n)}$, the channel data $\mathrm{RF}^{(n)}_i$, and
optionally the receive apodization. All published variants of
ultrafast compounding (PWC, OPW, virtual-source diverging-wave
compounding, multi-plane-wave Hadamard schemes, sparse synthetic
aperture) differ only in their derivation of $\tau_{tx}^{(n)}$. The aim of
the remainder of this section is to make that statement precise and to
propose a single replacement that subsumes all of them.

\begin{narrowfig}
\centering
\includegraphics[width=\figw{0.6}]{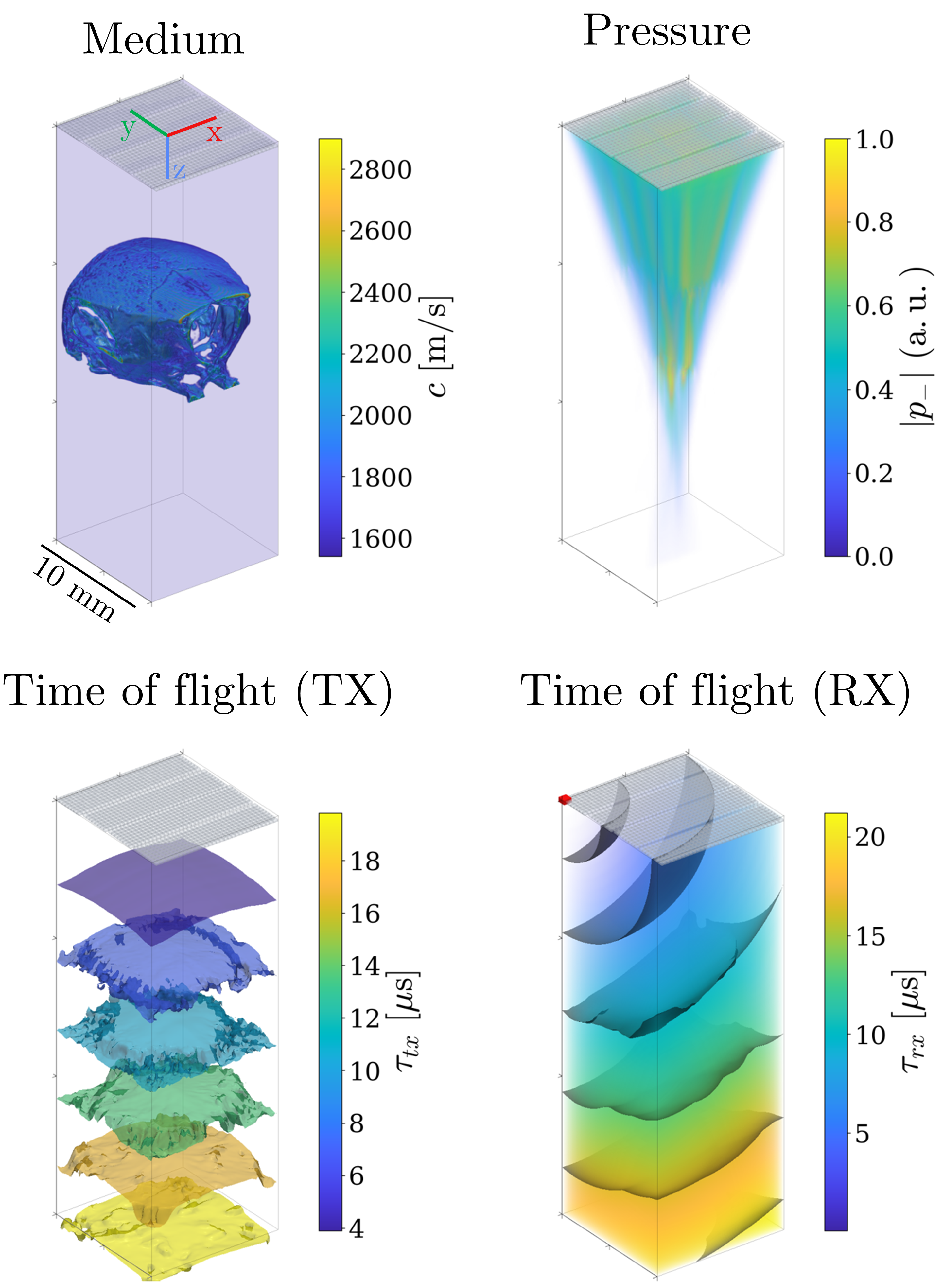}
\caption{Three-dimensional time-of-flight model of the delay-and-sum
beamformer of Eq.~\eqref{eq:das-general}, illustrated on a mouse-skull
medium. Top left, the medium: a 3D speed-of-sound map with an embedded mouse
skull in an otherwise homogeneous 1540~m/s background. Top right, the pressure:
a maximum-intensity projection of the forward-simulated transmit field
peak negative pressure propagated through the medium. Bottom left, the transmit
time-of-flight map
$\tau_{tx}(\mathbf{r})$, drawn as iso-depth surfaces from $z=5$ to $30$~mm
in $5$~mm steps. Color encodes the first-arrival time of the transmitted
wavefront at each voxel. Bottom right, the receive time-of-flight map
$\tau_{rx}(\mathbf{r}, \mathbf{r}_i)$ for a corner element (red marker),
computed here with an eikonal solver through the heterogeneous medium to
illustrate the capability of the pipeline. The experimental reconstructions
in this work instead use the homogeneous straight-line receive model of
Eq.~\eqref{eq:tau-rx}, as discussed in the footnote of
Section~\ref{ssec:general-das} and in Section~\ref{sec:discussion}. Each
volume gives the voxel-to-element travel time, and the DAS contribution of
channel $i$ to voxel $\mathbf{r}$ is sampled from $\mathrm{RF}^{(n)}_i$ at
the round-trip time $\tau_{tx}^{(n)}(\mathbf{r}) +
\tau_{rx}(\mathbf{r}, \mathbf{r}_i)$.}
\label{fig:tof-beamforming}
\end{narrowfig}

\subsection{Geometric Transmit TOF: A Common Approximation}
\label{ssec:tau-tx-geometric}

We first formalize the geometric model used by published transmit schemes.
Each fired element is treated as a point source emitting at time
$t_j^{(n)}$, propagation is assumed to be a straight-line at speed $c$, and the
transmit wavefront at voxel $\mathbf{r}$ is identified with its earliest
arrival:
\begin{equation}
  \tau_{tx}^{\text{geom},(n)}(\mathbf{r})
    \;=\;
  \min_{j \in \mathcal{A}_{tx}^{(n)}}\!\left[\,
    t^{(n)}_j + \frac{\lVert \mathbf{r} - \mathbf{r}^{(n)}_{tx,j} \rVert}{c}
  \,\right].
  \label{eq:tau-tx-geom}
\end{equation}
\Eqnref{eq:tau-tx-geom} is the unifying ancestor of the
emission-specific delay laws in widespread use (plane-wave, diverging-wave,
focused, orthogonal-plane-wave on RCAs, sparse/synthetic-aperture, and
multi-plane-wave Hadamard sequences), each recovered by an appropriate
choice of the transmit delays $t^{(n)}_j$ and aperture
$\mathcal{A}_{tx}^{(n)}$~\cite{montaldo2009coherent,papadacci2014high,provost20143d,LeMoign2023-VirtualSources,Flesch2017-4DOPW,Sauvage2018-RCA,rabut20194d}.

This geometric model thus unifies all standard transmit schemes,
but at the cost of a strong physical assumption: that the transmitted field
at $\mathbf{r}$ is well-approximated by the straight-line first-arrival
from the transmit aperture. This assumption is exact for an infinite,
continuous, unapodized aperture in a homogeneous medium emitting a
delta-impulse, and approximate to varying degrees otherwise. It also
becomes formally ill-defined for transmit patterns in which the coherent
wavefront is not the envelope of point-source contributions: multifocus,
crossed-beam, Bessel, cylindrical, and aberrated transmits all fall into
this category, as does any transmit in which the medium model
$c(\mathbf{r})$ is heterogeneous. For these cases a single
$\tau_{tx}^{(n)}(\mathbf{r})$ cannot be written in closed form and must be
obtained otherwise.

\subsection{Simulated Transmit TOF}
\label{ssec:tau-tx-simulated}

We propose to replace \eqnref{eq:tau-tx-geom} with a lookup into a
precomputed transmit-arrival-time field
$T^{(n)}(\mathbf{r})$:
\begin{equation}
  \boxed{\;
  \tau_{tx}^{(n)}(\mathbf{r}) \;=\; T^{(n)}(\mathbf{r}) \;}.
  \label{eq:tau-tx-tof}
\end{equation}
For each transmit pattern $n$, $T^{(n)}(\mathbf{r})$ is obtained by simulating
forward wave propagation of the transmit
$\{(\mathbf{r}^{(n)}_{tx,j},\, t^{(n)}_j,\, w^{(n)}_j)\}$ through an assumed
medium $c(\mathbf{r})$ and extracting, at every voxel $\mathbf{r}$, the
first-arrival time of the transmit field. The simulation is performed once
per transmit pattern, off-line, and the resulting scalar field
$T^{(n)}(\mathbf{r})$ is then reused for every coherent frame acquired with
that pattern.

\paragraph{Choice of forward solver} The framework is agnostic to the
simulation engine. Four instantiations span the relevant cost/fidelity
range. (i) Eikonal first-arrival
solvers~\cite{Sethian1999-FastMarching} ($\lvert\nabla T\rvert = 1/c$)
capture refraction but not diffraction and are cheapest, suited to
refraction-dominated regimes such as transcranial
imaging~\cite{Jiang2023-RayTransCranial}. (ii) The one-way angular
spectrum method (ASM) captures
diffraction and finite-bandwidth effects and propagates through a
heterogeneous $c(\mathbf{r})$ (forward propagation only, so it omits
reverberation), and scales on GPU to the $\mathcal{O}(\textrm{cm}^2)$
apertures and $\mathcal{O}(\textrm{cm}^3)$ volumes of 3D ultrafast imaging,
and is used here for $T^{(n)}(\mathbf{r})$.
(iii) Pseudospectral / split-step full-wave
solvers~\cite{treeby2010kwave,Stanziola2023-jWave,Cueto2022-Stride}
capture refraction and diffraction jointly and, in differentiable
variants, admit a downstream gradient w.r.t.\ $c(\mathbf{r})$.
(iv) Finite-difference time-domain (FDTD) full-wave solvers such as
Fullwave~\cite{Pinton2009-Fullwave,Pinton2021-Fullwave2} add
absorption and nonlinearity for the highest-fidelity regime.
For homogeneous media without absorption or nonlinearity, all four solvers
predict identical first-arrival times to within numerical precision. The
distinctions become significant only when $c(\mathbf{r})$ is heterogeneous
or when bandwidth-dependent diffractive effects dominate. In the canonical
infinite-plane-wave-on-homogeneous-medium limit, $T^{(n)}(\mathbf{r})$
recovers the closed-form PWC delay~\cite{montaldo2009coherent} to
numerical precision.

\paragraph{Extraction of the first-arrival time} Given a simulated transmit
pressure field $p^{(n)}_{tx}(\mathbf{r}, t)$, $T^{(n)}(\mathbf{r})$ is
extracted as the time of the envelope peak of the first coherent
wavefront of $p^{(n)}_{tx}(\mathbf{r}, \cdot)$. We use the peak rather
than the onset because the peak marks the coherent center of the
transmitted pulse and is insensitive to the low-amplitude pre-arrival
ringing of the simulator. Implementation details are given in
Section~\ref{sec:methods}. Alternative definitions (onset by threshold
crossing, time-of-first-zero-crossing, phase-coherence-weighted average)
would mainly change the result at voxels with multipath, such as the
field-of-view edges of the multifocus transmit, where the peak arrival is
ambiguous.

\paragraph{Relation to wavefield-correlation beamformers}
\Eqnref{eq:tau-tx-tof} should be distinguished from wavefield
correlation (WFC) beamformers~\cite{Schwab2018-FourierSplitStep,
Ali2021-FourierSA,Zhuang2026-WFCautofocus}, which replace
\eqnref{eq:das-general} entirely with a shot-profile-migration imaging
condition: forward-propagate the transmit pulse, back-propagate the received
channel data, and correlate complex wavefields voxel-by-voxel. WFC captures the
same diffractive transmit physics as our $T^{(n)}(\mathbf{r})$ but also
restructures the receive path and discards the scalar TOF abstraction. In this
sense, the proposed lookup is the single-dominant-arrival reduction of
shot-profile migration: it collapses the complex transmit wavefield to one
arrival time per voxel, which is accurate when one coherent arrival dominates
and discards the amplitude and multipath information that WFC retains. The
proposed method retains DAS, preserves the per-channel receive sum, and is
therefore a drop-in retrofit for existing 3D ultrafast beamformers, with
computational cost amortized across frames sharing a transmit pattern. WFC and the
present method address the same physical problem from opposite ends of an
architectural spectrum. Section~\ref{sec:discussion} returns to this comparison.

Substituting \eqnref{eq:tau-tx-tof} into
\eqnref{eq:das-general} defines the beamformer used throughout the
remainder of this work.

\section{Methods}
\label{sec:methods}

We demonstrated this framework on three experimental settings that
together established the application-dependence of the optimal transmit
pattern. The first was a homogeneous anechoic agar phantom imaged with
four transmit patterns spanning the range of practical 3D transmits in a uniform medium. The second was a skull-phantom configuration, a
resin-printed mouse skull embedded in agar with an anechoic lesion in
the right hemisphere, used to compare plane-wave and partially focused
compounding and test whether a transmit whose wavefront better conformed
to the skull geometry outperformed the plane-wave baseline. The third
was a non-invasive in vivo acquisition of a mouse brain through intact
skin and intact skull, again with both plane-wave and partially
focused transmit schemes, testing whether the skull-phantom ordering carried
through power Doppler vessel intensity in vivo.

\subsection{Imaging hardware and acquisition}
\label{ssec:methods-hardware}

All experiments were acquired on a Verasonics (Verasonics Inc., Kirkland, WA, USA) Volumetric System with four Vantage~256 research scanners
driving a 1024-element matrix array (Vermon (Vermon S.A., Tours, France) Matrix1024-8, 7.8125~MHz transmit
frequency, 0.3~mm pitch, $32 \times 32$ active elements arranged in four $32
\times 8$ panels separated by 1 element). Each coherent frame consisted of $N_{tx} = 25$ transmits
arranged on a steered grid with $\pm 6^\circ$ maximum steering on each lateral
axis (theta, alpha), and each transmit was a $1.5$-cycle tone burst at the
center frequency for phantom experiments and 3 cycles in vivo. In vivo
acquisitions were acquired at a pulse repetition frequency of 6250~Hz, yielding
an effective compounded-volume rate of 250~Hz. Data was beamformed at a
$\lambda/2$ sampling grid with a GPU-accelerated CUDA beamformer. Beamforming
was run on a workstation with two Intel Xeon Silver~4214R CPUs (24 cores),
251~GB of RAM, and four NVIDIA GeForce RTX~3090 GPUs (24~GB each). Distributed
across all four GPUs, the ASR-TOF (\texttt{asr}) beamformer reconstructed the
25-angle partially focused in vivo acquisition at approximately 28 compounded
volumes per second (35~ms per volume) on the $102\times102\times77$ ($\lambda/2$)
grid, with the per-emission transmit-TOF field precomputed once off-line
(Section~\ref{sec:simulation}) and reused across all frames.

Our prior 3D transcranial functional-ultrasound and localization-microscopy
studies used 5-angle plane-wave compounding at an effective frame rate of
500~Hz and a pulse repetition frequency of
2500~Hz~\cite{jones2024non,jones2025non,Jake2023SR,DeRuiterRobot,BelgharbiRobot}.
The pulse repetition frequency used here was increased 2.5-fold and now supports
25-angle compounding at a 250~Hz volume rate. To isolate the effect of the number of
compounding angles at a fixed volume rate, the 25-angle plane-wave acquisition
was also reconstructed with 5 angles by compounding only 5 of the 25 transmit
angles per volume, which preserves the 250~Hz volume rate
(\suppfigref{S1}).

\subsection{Anechoic agar phantom acquisition}
\label{ssec:methods-transmits}

For the in-vitro experiments, we used anechoic-lesion phantoms, which provide a
good proxy for the system noise floor due to the low signal amplitude nature of blood flow compared to tissue.

The first experiment used an agar phantom containing a 3~mm-diameter cylindrical
anechoic lesion in the middle of the field of view at about 13~mm depth. The
agar was 2 percent w/v agarose (Invitrogen Ultrapure Agarose, Thermo Fisher
Scientific) with 0.2 percent w/v Al$_2$O$_3$ (Electron Microscopy Sciences).
Four transmit patterns were evaluated on this phantom.

The first pattern was a standard steered plane-wave compounding used as the canonical baseline. The second
was a focused wave at 25~mm focal depth, chosen so that its wavefront curvature
approximates that of the top of the mouse skull. The third was a multi-focus
4-way transmit, a single emission simultaneously focused on four off-axis points
$(\pm 1.6, \pm 1.6, 20)$~mm. The per-element delays are the piecewise minimum of
the four single-focus contributions. At the center of the field of view, the
field is highly diffractive and has no closed-form $\tau_{tx}$, so the geometric
envelope of \eqnref{eq:tau-tx-geom} fails to predict the interference
structure. The fourth was an aberrated plane wave, a nominally plane-wave
transmit with 100~ns root-mean-square (RMS) Gaussian aberration applied to the per-element delays
at coherence length $1.0$~mm. The aberration was hardware-imposed rather than
medium-imposed, which separates transmit-delay error from acoustic refraction.

The four transmit schemes spanned a range of practical 3D ultrafast
transmits: plane wave as the control, focused as a curved wavefront
matched to the curved skull, multi-focus as a highly diffractive case
with no closed-form delay law, and aberrated as an example of an
arbitrary wavefront. For each transmit pattern, the simulated TOF
$T^{(n)}(\mathbf{r})$ was precomputed by ASM as described in
Section~\ref{sec:simulation}.

\subsection{Skull-phantom acquisition}
\label{ssec:methods-skull}

The second experiment used the same agarose base with an added resin-printed
mouse skull. An anechoic lesion was placed in the right hemisphere, and tissue
on the contralateral side served as the background reference. Two transmit schemes (a
standard plane wave and a partially focused transmit at 45~mm focal depth,
chosen to match the focal depth used in vivo) were acquired and beamformed with
$T^{(n)}(\mathbf{r})$ derived from the same homogeneous medium model used for
the agar-only phantom. The medium model was deliberately not updated to include
the skull, so that the reconstruction quality reported here reflected both the
change in transmit scheme and the limit of a homogeneous-medium
$T^{(n)}(\mathbf{r})$ in the presence of an unmodeled aberrator.

On a further skull-phantom acquisition with the transmit focused at 25~mm, we
additionally tested masking the transmit contributions in receive: each voxel
was compounded only where the forward-simulated transmit pressure field
$p^{(n)}_{tx}(\mathbf{r})$ exceeded a threshold, so that poorly-insonified
regions were excluded from the sum (\suppfigref{S2}).

\subsection{In vivo acquisition}
\label{ssec:methods-invivo}

In vivo imaging was performed on a 12-week-old C57/B6 female mouse. The animal was induced under a mixture of 5\% isoflurane and medical air and maintained using a 2\% mixture. The probe was coupled non-invasively to the depilated intact scalp
through ultrasound gel, and the transducer was placed 9~mm from the animal's head. All animal procedures were
approved by the UNC Institutional Animal Care and Use Committee. Two transmit schemes, plane-wave and
partially focused (focus @45~mm) steering, were acquired with the same scanner continuously as in \cite{Jake2023SR}
and the same matrix array as the phantom experiments.

\subsection{Transmit time-of-flight simulation}
\label{ssec:methods-asm}
\label{sec:simulation}

For every transmit pattern, the transmit TOF field $T^{(n)}(\mathbf{r})$
was precomputed with the GPU one-way angular spectrum method (ASM) solver as in
~\cite{Pinton2026-ASM}, operating here in a homogeneous medium model
$c(\mathbf{r}) \equiv c_0$. ASM was chosen over a 3D FDTD or
pseudospectral full-wave solver because it is roughly two orders of magnitude
cheaper than a 3D full-wave simulation of the same
$15\times15\times32~\text{mm}^3$ volume with the Fullwave solver of Pinton et
al.~\cite{Pinton2009-Fullwave,Pinton2021-Fullwave2}. In the homogeneous medium
used here, ASM and the closed-form plane-wave delay law agree, so for a plane wave, a conventional geometric model is essentially
exact. The agreement degrades as soon as the wavefront converges. For a 4-way multifocus transmit or for an arbitrary wavefront, no closed-form law exists. ASM is
used because it captures the diffractive transmit structure these schemes
carry. The same ASM solver also accepts a
heterogeneous, skull-aware $c(\mathbf{r})$, so the framework is not restricted to
the homogeneous case. The homogeneous model is used here so that the imaging
gains can be attributed to the transmit wavefront shape alone, and we leave the
skull-aware extension to future work.

\begin{narrowfig}
\centering
\includegraphics[width=\figw{0.85}]{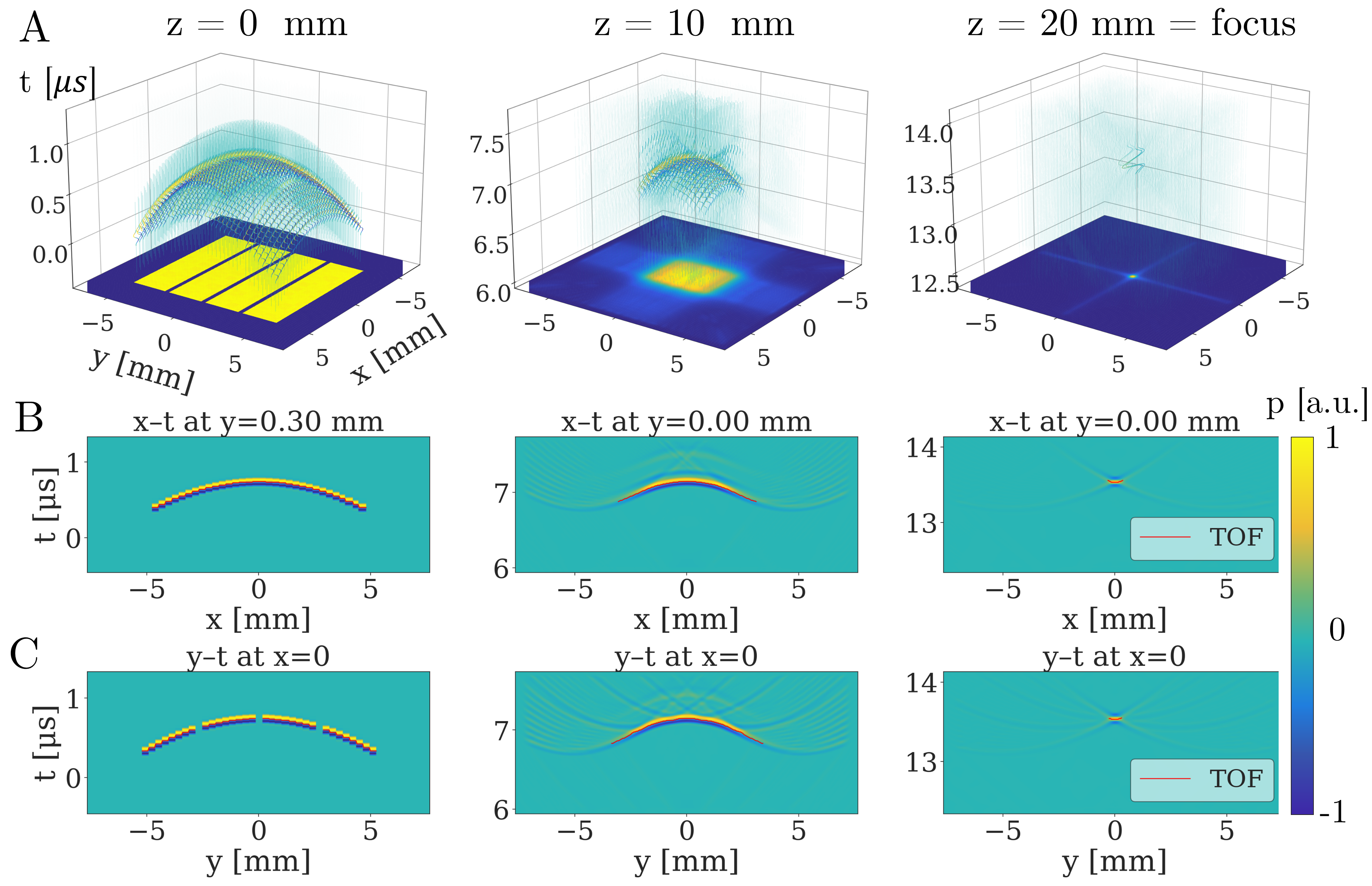}
\caption{Angular spectrum forward propagation of a focused transmit
($F\#=2.5$, focal depth 20~mm). Columns: depth planes at
$z=0$, $z=10$~mm, and $z=20$~mm (focus). (A)~3D rendering of the
initial pressure field at the array plane, with the maximum-intensity
projection of the peak positive pressure shown for the propagated
volume. (B)~Axial-lateral middle slice of $p^{(n)}_{tx}(\mathbf{r},t)$
at the corresponding propagation time. (C)~Axial-elevation middle slice
at the same time.}
\label{fig:asm-propagation}
\end{narrowfig}

\paragraph{Transmit aperture and simulation grid} The 1024-element matrix array
of Section~\ref{ssec:methods-hardware} was represented in the simulation as an
ensemble of rigid-piston elements, each with a $0.3$~mm active face, placed at
the calibrated element positions rather than the nominal layout so that the
simulated transmit wavefront and the receive DAS sum referenced an identical
aperture geometry. Each element emitted a single cycle tone burst at the
$7.8125$~MHz center frequency with the transmit-pattern per-element delay
$t^{(n)}_j$ and apodization $w^{(n)}_j$ applied. The superposition of the
weighted bursts defined the initial pressure field $p^{(n)}_{tx}(x,y,t;z\!=\!0)$
at the array plane. This initial field was propagated in depth over a $15 \times
15 \times 32$~mm$^3$ volume sampled at $\Delta x = \lambda/4$ laterally and in elevation and
$\Delta z = \lambda/2$ axially. The lateral and elevation domains were zero-padded by a boundary
factor of $1/20$ of the aperture to suppress spectral wraparound. The medium
was modeled as homogeneous with speed of sound $c_0 = 1480~\text{m\,s}^{-1}$ for
phantom imaging and $c_0 = 1540~\text{m\,s}^{-1}$ in vivo, density $\rho_0 =
1040~\text{kg\,m}^{-3}$, absorption $\alpha_0 =
0.5~\text{dB\,cm}^{-1}\,\text{MHz}^{-1}$, and nonlinearity parameter $\beta =
3.75$. The same homogeneous model was used for the agar phantom, the skull
phantom, and the in vivo acquisition. The result of one propagation was a
complex pressure field $p^{(n)}_{tx}(\mathbf{r},t)$ on the simulation grid,
illustrated in \figref{fig:asm-propagation} for a focused transmit with a focal depth of $20$ mm.

\paragraph{First-arrival time extraction}
The transmit TOF $T^{(n)}(\mathbf{r})$ was extracted voxel-wise from the
envelope $\lvert p^{(n)}_{tx}(\mathbf{r}, t) \rvert$ of the simulated
pressure trace as
\begin{equation}
  T^{(n)}(\mathbf{r}) \;=\;
  \arg\max_t \;
    \lvert p^{(n)}_{tx}(\mathbf{r}, t) \rvert,
  \label{eq:tof-extract}
\end{equation}
the peak of the first coherent transmit wavefront arriving at
$\mathbf{r}$. 

Each transmit pattern was simulated once on a single GPU, off-line, at a
cost of tens of seconds to about two minutes per transmit depending on the
simulation grid (${\approx}100$~s per transmit, or ${\approx}40$~min for the
full 25-transmit pattern, on the in vivo grid used here), and the resulting
$T^{(n)}(\mathbf{r})$ array was reused for every coherent frame
acquired with that pattern. This precomputed $T^{(n)}(\mathbf{r})$ was
the only emission-specific input to the receive beamformer: it entered
the unified DAS sum through the transmit-TOF lookup of
\eqnref{eq:tau-tx-tof}, as described next in
Section~\ref{ssec:methods-bf}.

\subsection{Beamforming}
\label{ssec:methods-bf}

For every acquisition, the compounded image was reconstructed using the
unified DAS formulation of \eqnref{eq:das-general} with the
transmit TOF given by the lookup of \eqnref{eq:tau-tx-tof}. The
DAS implementation ran on GPU and operated
directly on in-phase/quadrature (IQ) data, with a depth of $1.2$-$30$~mm, a
$\pm 5$~mm lateral and elevational field of view sampled at
$\lambda / 2$ per axis and restricted to an F-number of $1.5$. The receive speed of sound 
matched the transmit simulation values mentioned above.

\subsection{Power Doppler}
\label{sec:methods_pd_profile}

A singular-value decomposition was applied to a 4000-frame raw IQ stack from the in vivo acquisition, and the
largest 20\% of singular values (800 of 4000), the lowest-order and
highest-energy modes that carry tissue clutter, were removed to isolate the
blood-flow signal, with the same cutoff applied to every acquisition. Power
Doppler volumes were formed by integrating over a sliding 1.0~s window (250
compounded volumes at the 250~Hz volume rate), stepped every 10 volumes
(40~ms). This
yields a time-resolved 4D power Doppler sequence, shown for the partially
focused acquisition in the animation of \suppfigref{S3}. A
representative power Doppler volume was formed by summing this stack over time.
Maximum-intensity projections (MIP) were then computed in the coronal and
sagittal planes for display as 2D images.

\subsection{Imaging metrics}
\label{ssec:methods-metrics}

For each transmit pattern we reported (i)~the per-element transmit delay
profile, (ii)~the simulated TOF map $T^{(n)}(\mathbf{r})$ on a central
axial slice, (iii)~the compounded B-mode in axial-lateral and
axial-elevation views, and (iv)~quantitative image quality.

\paragraph{Contrast-to-noise ratio (phantom)} For the anechoic agar and
skull-phantom acquisitions, the contrast-to-noise ratio was computed in
three-dimensional voxel space and reported in decibels as $\mathrm{CNR} =
20\log_{10}\!\left(|\mu_b - \mu_\ell| / \sigma_\ell\right)$, where $\mu_b$ and
$\mu_\ell$ are the background and lesion means and $\sigma_\ell$ is the standard
deviation of the lesion values. In the anechoic agar phantom, the lesion was a
cylinder with diameter of 3~mm and the background was an annulus around the
lesion with thickness of 1.5~mm. Both masks were restricted to a $\pm 3$~mm
elevation slab centered on the lesion. The same lesion mask was used across all
transmit schemes. For the skull-phantom acquisitions the region-of-interest (ROI) definition switched to a
right-hemisphere lesion cylinder with a left-hemisphere background cylinder of
equivalent volume.

\paragraph{Signal-to-noise ratio (in vivo)} For each profile on the 2D
power Doppler MIPs (\figref{fig:invivo-pw-foc}E and G), we estimated the
signal-to-noise ratio (SNR) along the line itself, using the shared peaks as signal
and a low percentile of the same dB curve as a noise floor. The signal level was
the mean of the dB curve over the shared peaks, the noise floor was the $20$th
percentile of the same curve as a robust estimate. The reported
$\Delta\mathrm{SNR}$ was the focused-minus-plane-wave difference of these SNR
values. Because all quantities were computed on the same
per-profile-peak-normalized dB curve, any common offset cancels and
$\Delta\mathrm{SNR}$ is independent of the normalization.

\section{Results}
\label{sec:results}

\subsection{Anechoic agar phantom: uniform speckle for the plane wave,
higher lesion CNR for the partial focus}
\label{ssec:results-phantom}

\begin{widefig}
\vspace{0mm}
\setlength{\unitlength}{1\textwidth}
\centering
\includegraphics[width=\figw{1.0}]{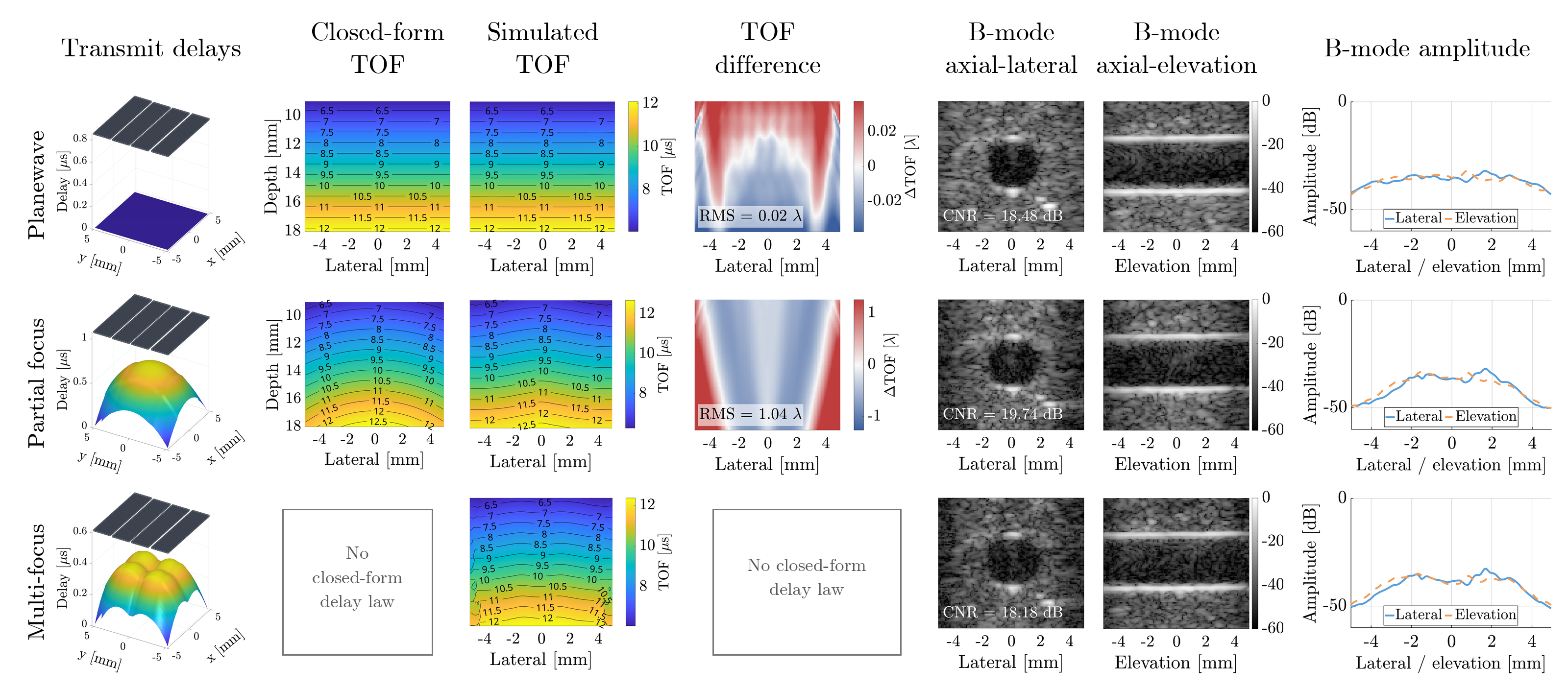}
\caption{Three transmit patterns on the anechoic agar phantom. Rows
correspond to the plane wave, the focused transmit and the 4-way
multifocus transmit, and each column is headed with what it shows.
\emph{Transmit delays}: the per-element delay profile across the
matrix array, with $x$ the lateral and $y$ the elevational aperture axis. \emph{Closed-form TOF}: the transmit TOF from the closed-form delay law of
each scheme, on the central axial-lateral slice: planar wavefronts ray traced
at the steering angle for the plane wave, and spherical wavefronts ray traced
from the focus for the partially focused transmit. The
multifocus row carries no map there because a 4-way multifocus transmit has no
closed-form delay law.
\emph{Simulated TOF}: the map $T^{(n)}(\mathbf{r})$ from the angular spectrum
solver, same slice. \emph{TOF difference}: the difference between the two, in fractions of a
wavelength. The map is the central axial-lateral slice over the whole field of
view, and the annotated RMS is quoted over that same slice. All maps are for transmit 1, at zero
steering angle. \emph{B-mode axial-lateral} and \emph{B-mode axial-elevation}:
the compounded B-mode on those two central slices, with the lesion
contrast-to-noise ratio annotated on the axial-lateral view only, since
the lesion ROI is a cylinder defined in the depth-lateral plane.
\emph{B-mode amplitude}: the lateral and elevational amplitude averaged over the
$9.5$--$11$~mm depth slab, a uniform region of the phantom above the lesion.
Each row uses a single forward simulation precomputed once per
transmit pattern. The same DAS formulation is applied to every row and
only $T^{(n)}(\mathbf{r})$ changes.}
\label{fig:phantom-matrix}
\end{widefig}

\begin{narrowfig}
\centering
\includegraphics[width=\figw{1.0}]{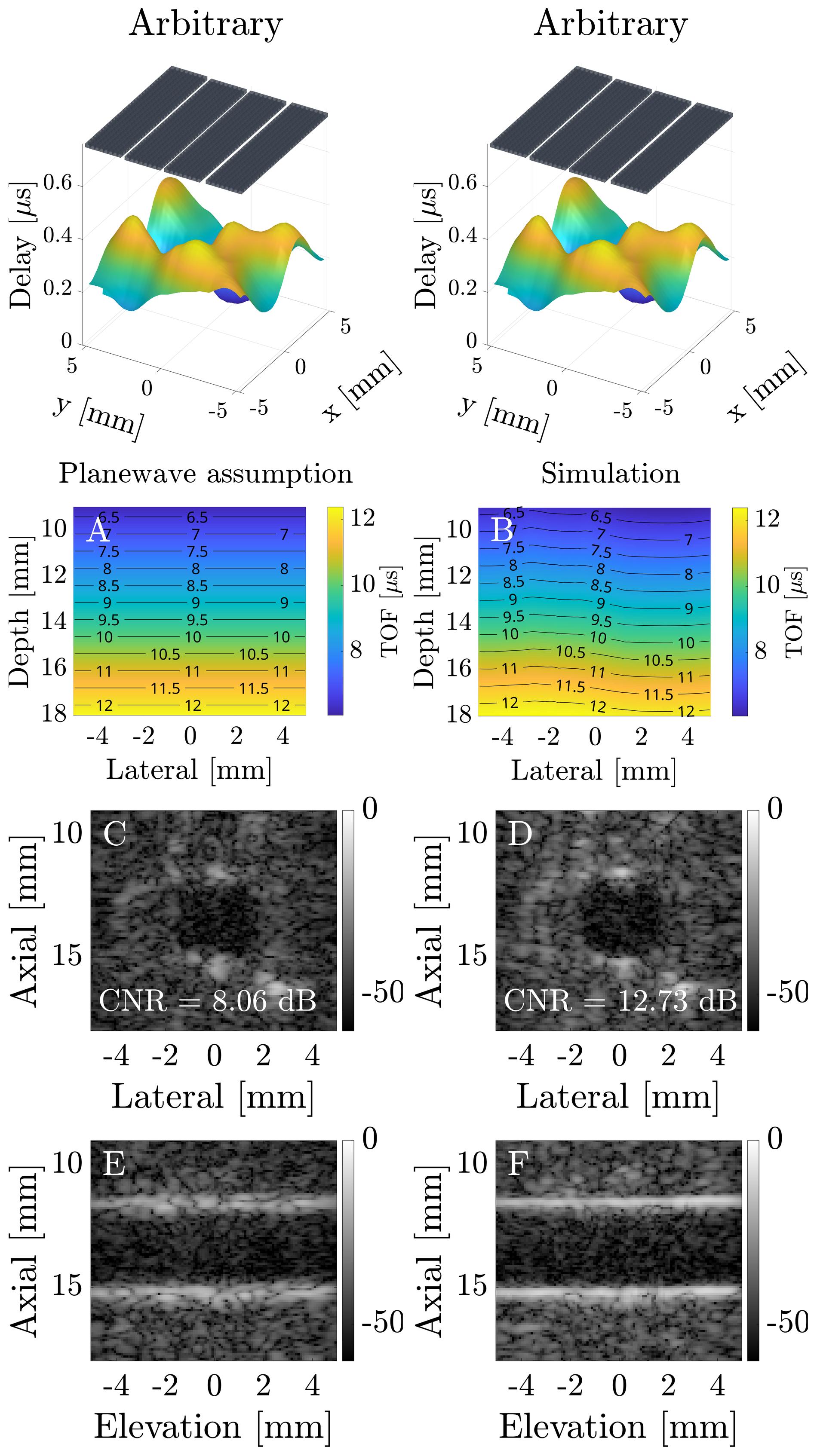}
\caption{The arbitrary transmit: a plane wave carrying a $100$~ns RMS
Gaussian aberration with a $1.0$~mm coherence length, on the same
anechoic agar phantom. The top row repeats the per-element transmit
delay profile under both assumptions: the transmit is the same, only the
beamformer's model of it changes. The two columns compare those transmit-leg
assumptions, a plane-wave delay law (left) against the angular spectrum
simulation (right). (A, B)~Transmit TOF on the central axial-lateral slice
under each assumption. (C, D)~Compounded B-mode on the central axial-lateral
slice, with the lesion contrast-to-noise ratio annotated. (E, F)~The same on
the central axial-elevation slice. The plane-wave delay law is the one
recovered from the same sequence acquired without the aberrator, so the left
column is what a standard DAS pipeline, unaware of the aberration, would
reconstruct. Only $T^{(n)}(\mathbf{r})$ differs between the columns. The
receive sum, apodization and compounding are identical.}
\label{fig:arbitrary-transmit}
\end{narrowfig}
\begin{narrowfig}
\centering
\includegraphics[width=\figw{0.85}]{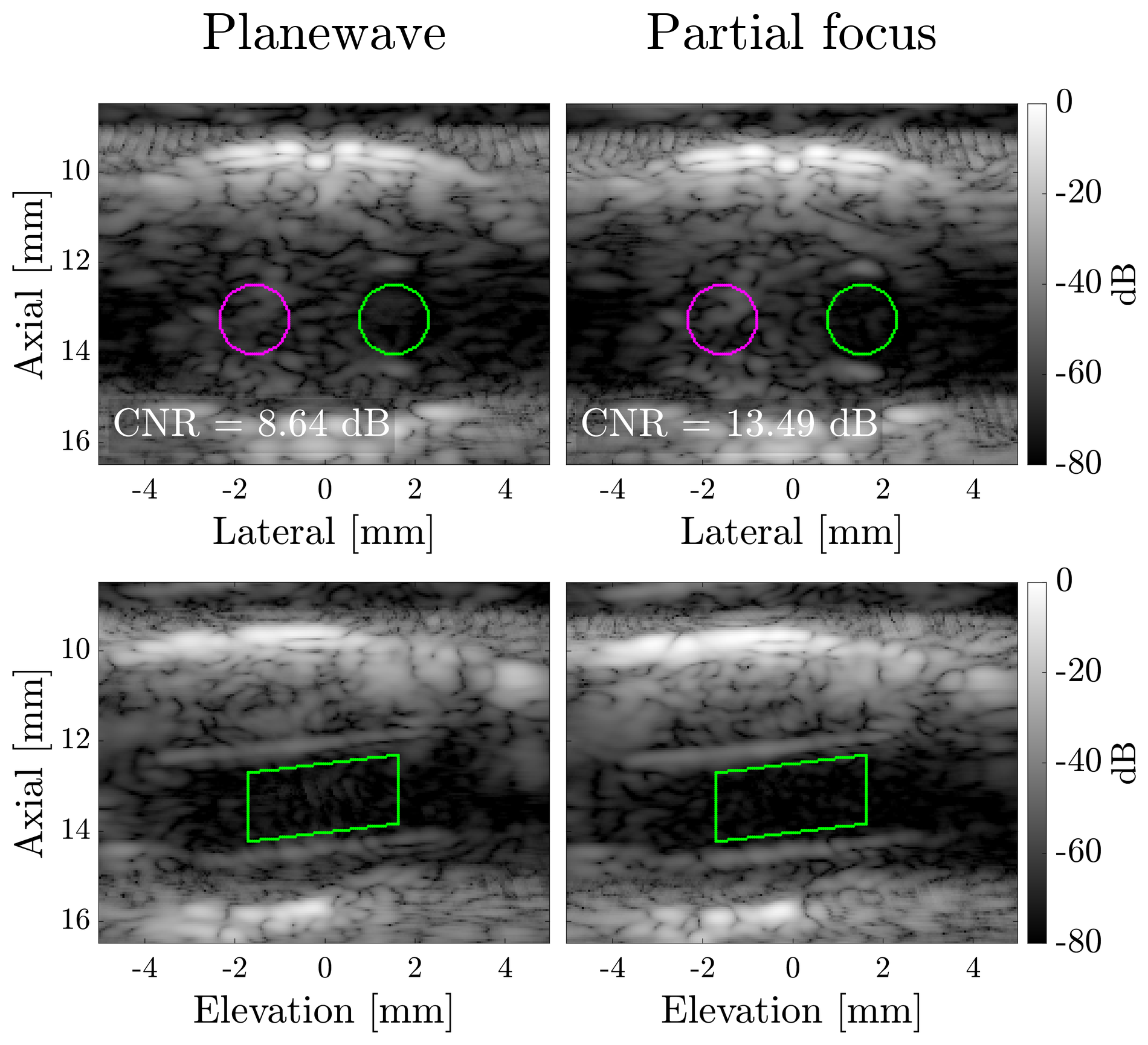}
\caption{Resin-printed mouse skull over an agar lesion. Columns:
plane wave (left) and partially focused transmit at 45~mm (right).
Rows: coronal middle slice (top) and sagittal middle
slice (bottom). The green perimeter outlines the lesion region used
for CNR, on the right side of the skull. The magenta perimeter marks
the contralateral background region on the left side. Both columns share the single dB
scale shown at the right of each row. $T^{(n)}(\mathbf{r})$
is computed from the homogeneous agar-equivalent medium model, with no
skull included.}
\label{fig:skull-pw-foc}
\end{narrowfig}
\begin{fullpagefig}
\centering
\includegraphics[width=\figw{1.0},height=0.78\textheight,keepaspectratio]{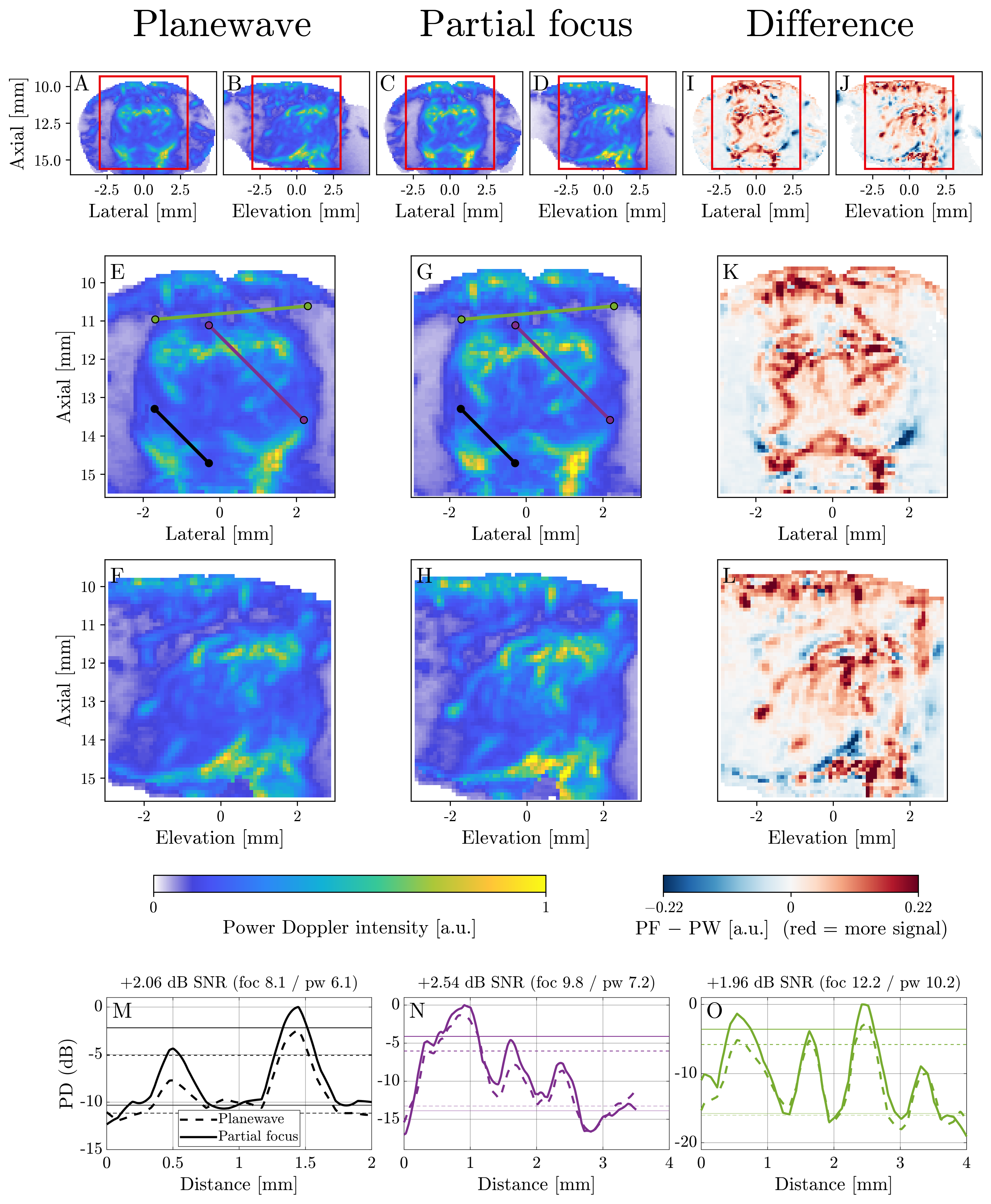}
\caption{In vivo mouse brain power Doppler maximum-intensity
projections collapsed in time, for a plane wave (left column), for a
partially focused transmit at 45~mm (middle column), and for their
difference (right column). (A to D)~Full field of view: coronal MIP
(A) and sagittal MIP (B) for the plane wave, coronal MIP (C) and
sagittal MIP (D) for the partial focus. The red rectangles mark the
region enlarged in the two rows below. (E to H)~Enlarged views of the
same MIPs: coronal (E) and sagittal (F) for the plane wave,
coronal (G) and sagittal (H) for the partial focus. (I to L)~Difference
images, computed as partial-focus minus plane-wave power Doppler
intensity, over the full field of view in the coronal (I) and sagittal
(J) view and enlarged in the coronal (K) and sagittal (L) view. The
difference uses a diverging red-white-blue color scale on which red
marks more power Doppler signal with the partial focus, blue marks
less, and white marks no change, and it is masked outside the brain.
The plane-wave and partial-focus panels share the color scale at the
lower left and the difference panels use the scale at the lower right.
The enlarged panels are obtained by cropping the 3D power Doppler
volume to the zoom box and re-projecting over the cropped slab, so
vessels outside the slab are excluded. Three line profiles are overlaid on the
enlarged coronal panels (E)~and~(G), at regions where vessel signal is evident.
(M to O)~For each profile, the power Doppler intensity along the line for the
plane-wave (dashed) and partially focused (solid) acquisitions, in dB referenced
to the per-profile peak across methods. For each acquisition the per-method
signal level (mean of the dB curve over the shared peaks) and noise floor
($20$th percentile of the curve) are drawn as horizontal lines, and the panel
title reports the resulting per-method SNR and the focused-minus-plane-wave
$\Delta$SNR. Both reconstructions use
$T^{(n)}(\mathbf{r})$ computed from the homogeneous medium model with
brain-tissue sound speed, and the emission-specific
$T^{(n)}(\mathbf{r})$ is the only input that differs between them.}
\label{fig:invivo-pw-foc}
\end{fullpagefig}

\Figref{fig:phantom-matrix} summarizes three transmit patterns reconstructed
under the unified framework on the same anechoic agar phantom, and
\figref{fig:arbitrary-transmit} treats the arbitrary, aberrated transmit
separately. Rows of \figref{fig:phantom-matrix} correspond to the
transmit patterns (plane wave, partially focused, multifocus) and columns show, from left
to right, the per-element transmit delay profile across the matrix array, the
transmit TOF from the closed-form delay law of each scheme (planar wavefronts
for the plane wave, spherical wavefronts ray traced from the focus for the
partial focus), the central axial-lateral slice of the
simulated TOF $T^{(n)}(\mathbf{r})$, the difference between the two, the
compounded B-mode in the axial-lateral view, the compounded B-mode in the
axial-elevation view, and the lateral and elevational B-mode amplitude averaged
over the $9.5$--$11$~mm depth slab, a uniform region of the phantom above the
lesion. The TOF map shown is for the first transmit, at zero
steering angle.

The difference column quantifies how far the closed-form delay law departs from
the simulated transmit field, in fractions of a wavelength. The RMS is quoted
over the whole central slice displayed. For the plane wave the two agree to
$0.023\,\lambda$ RMS. For the focused transmit the disagreement grows to
$1.043\,\lambda$, more than a full period of transmit-leg phase, and it is
small on axis and largest toward the edges of the field of view. For the
multifocus transmit no closed-form law exists, so no difference is shown.

\paragraph{Plane wave} The TOF map shows parallel wavefronts, as expected. The
B-mode speckle is uniform and the lesion is clearly visible. The calculated
lesion CNR is 18.48~dB.

\paragraph{Focused wave} The TOF map shows curved wavefronts, with more
curvature on axis and flatter toward the edges of the field of view. In the
B-mode, the lesion speckle appears brighter on axis and dimmer toward the edges
of the field of view than for the plane-wave scheme. The slab profiles
(the B-mode amplitude column of \figref{fig:phantom-matrix}) make that trade-off explicit: over a uniform
region of the phantom the plane wave holds a relatively flat amplitude across both the
lateral and the elevational aperture, while the focused transmit gains on axis
and rolls off at the edges. The calculated CNR is
19.74~dB, about one dB more than the plane-wave scheme.

\paragraph{Multifocus 4-way} The per-element delays show a ``four-petal''
structure across the aperture. The simulated TOF map captures the on-axis
interference pattern and contains discontinuous TOF measurements at the edges of
the field of view. In the B-mode, the lesion speckle again appears brighter on
axis and dimmer toward the edges of the field of view than for the plane wave,
with a measured CNR of 18.18~dB, comparable to the plane-wave scheme.

\paragraph{Aberrated plane wave} Shown separately in
\figref{fig:arbitrary-transmit}. The per-element delays show an arbitrary
wavefront from the random aberration with Gaussian smoothing. The simulated TOF
map inherits the lateral variations of the aberrated wavefront. Beamformed under a plane-wave assumption, the transmit-leg error is
$0.955\,\lambda$ RMS, the same order as the $0.78\,\lambda$ that a $100$~ns
RMS aberration injects at this center frequency, and the lesion CNR falls from
$12.73$~dB to $8.06$~dB, so the simulated $T^{(n)}(\mathbf{r})$ recovers
$4.67$~dB on this acquisition. The lesion speckle appears uniform but with
lower contrast than the plane wave, about 5.8~dB less.

\subsection{Skull phantom: partial focus outperforms plane wave}
\label{ssec:results-skull}

\Figref{fig:skull-pw-foc} compares a plane-wave acquisition (left column) to
a partially focused transmit at 45~mm focal depth (right column), where the top
row represents the middle coronal slice and the bottom row the middle sagittal
slice. The lesion CNR is 8.64~dB for the plane wave and 13.49~dB for the
partially focused transmit, with the partial focus delivering higher contrast by
4.85~dB. Both reconstructions use a $T^{(n)}(\mathbf{r})$ computed from the
homogeneous agar-equivalent medium model, with no skull included.

\subsection{In vivo non-invasive transcranial mouse: partial focus
confirms the skull-phantom ordering}
\label{ssec:results-invivo}

The same ordering observed on the skull phantom carries through to
the in vivo non-invasive transcranial acquisition. Power Doppler
maximum-intensity projections collapsed in time
(\figref{fig:invivo-pw-foc}) show resolved cortical and subcortical
vessels under both transmit schemes. The top row gives the full field of view,
coronal in \figref{fig:invivo-pw-foc}A and C and sagittal in B
and D, and the red rectangles mark the region enlarged in the two rows
below (E to H). The partially focused scheme yields a visibly stronger
vessel signal in the imaging region, and the enlarged panels resolve
that gain on individual cortical and subcortical vessels in both the
coronal and the sagittal view. The difference images
(\figref{fig:invivo-pw-foc}I to L) localize where that gain falls.
Red dominates the center of the field of view in both the coronal and
the sagittal projection, where the partial focus recovers more vascular
signal than the plane wave. A few regions closer to the edges of the
field of view are blue, where the plane wave extracts more signal than
the partial focus. Quantitative line
profiles across three regions are overlaid on the enlarged coronal panels
(\figref{fig:invivo-pw-foc}E and G) and plotted in the bottom row
(\figref{fig:invivo-pw-foc}M to O), with solid lines
for the partial-focus compounding and dashed lines for the plane-wave
scheme. Signal-to-noise ratios of the major vessels are about 2 to
2.5~dB higher for partial focus than for the plane wave.

To separate the contribution of the number of compounding angles from that of
the transmit pattern, \suppfigref{S1} reconstructs the same in vivo
acquisition with 5-angle plane-wave, 25-angle plane-wave, and 25-angle
partial-focus compounding, the 5-angle version obtained by downsampling the
25-angle data at a fixed 250~Hz volume rate. Raising the plane-wave angle count
from 5 to 25, enabled by the higher pulse repetition frequency, produces the
largest improvement in vessel signal and speckle uniformity. At the matched
25-angle budget and constant data rate, the partial-focus transmit improves the
deep and peripheral vasculature further still.

\section{Discussion}
\label{sec:discussion}

\paragraph{Agar phantom} The plane-wave scheme offers the most uniform speckle
brightness (\figref{fig:phantom-matrix}), consistent with its more uniform
insonification. For the focused wave the energy concentrates on axis, so the
lesion speckle is brighter on axis and dimmer toward the edges of the field of
view than for the plane wave. This likely explains its slightly higher CNR (+1
dB) where more energy is concentrated on the lesion. For the multifocus 4-way transmit, the simulated TOF map captures the on-axis
interference of the four converging wavefronts, which no single virtual-source
delay law predicts, and the lesion remains clearly visible in the B-mode. The
aberrated plane wave has the lowest CNR, a consequence of the low
transmit-wavefront coherence imposed by the short coherence length (1~mm) and
large aberration (100~ns RMS). Even so, the lesion is still detected. Recovering the aberrated transmit with the simulated $T^{(n)}(\mathbf{r})$ is
the transmit-side counterpart of correcting a phase-screen aberrator. The
uniformity trade-off is the practical cost of partial focusing, and it is why
the plane wave remains the better default in a uniform medium even though the
focused transmit wins on lesion contrast. Across the three schemes, the
departure of the closed-form delay law from the simulated field is the error
that the lookup removes, and it grows with exactly the wavefront complexity
that makes a transmit useful through the skull: negligible for a plane wave,
larger once the wavefront converges, and undefined where no closed
form exists at all.

\paragraph{Skull phantom} Both skull-phantom reconstructions use a
$T^{(n)}(\mathbf{r})$ simulated in the homogeneous agar-equivalent medium, with
no skull in $c(\mathbf{r})$, so the comparison represents a floor: what the
transmit pattern alone buys when the medium model omits a strong aberrator.
A converging transmit improves on plane-wave
compounding far more through the skull than in a uniform medium: partial focus
gains 4.85~dB through the skull, against the roughly 1~dB the focused wave
gained in the agar phantom. The plane wave intersects the curved skull across a
range of incidence angles, and the regions of highest incidence angle lose the
most signal. The partially focused transmit, whose wavefront converges toward a
central focal region, meets the local skull surface closer to normal over a
larger fraction of the field of view and delivers more coherent pressure into
the imaging region.

\paragraph{In vivo} The same mechanism applies in vivo, with the partially
focused wavefront coupling more coherent pressure through the skull and into the
brain. The simulated
$T^{(n)}(\mathbf{r})$ is the only emission-specific input that differs between the
two reconstructions, so the gain in vessel intensity is attributable to the
transmit pattern itself, recovered under DAS by the ASM-derived TOF lookup. The
spatial pattern of the difference maps is what this mechanism predicts: the
gain concentrates in the center of the field of view and reverses in a few
peripheral regions, because partial focusing naturally narrows the
insonification toward the middle of the field of view and so trades pressure
at the edges for pressure on axis.
Because that comparison holds the number of angles and the volume rate fixed at
25 angles and 250~Hz, the in vivo gain cannot be attributed to the
compounding-angle count or the frame rate. \suppfigref{S1} makes the
point directly: the single largest improvement in image quality comes from
raising the angle count from 5 to 25, which the higher pulse repetition
frequency enables, and the partial-focus transmit then improves further on the
25-angle plane wave at constant data rate. The two gains are complementary.

\paragraph{Limitations} Our simulation framework was built to accept arbitrary wavefronts
and arbitrary media, but the forward simulations that beamformed the datasets in
this work were run in a homogeneous medium, with no skull entered into
$c(\mathbf{r})$. That choice isolates the emission-specific contribution of the
transmit wavefront relative to the plane wave. The simulated
$T(\mathbf{r})$ therefore carries no aberration correction since it is the
arrival-time field of the same transmit in the same homogeneous medium, and it
differs from that transmit's closed-form delay law only by the diffractive
structure quantified in \figref{fig:phantom-matrix}, so the transcranial gain reported here comes from the wavefront
coherence that a converging transmit maintains through the curved skull, not from
aberration correction by the simulation. In this homogeneous regime the distinct
value of the simulated $T(\mathbf{r})$ is for transmit schemes that have no closed-form
delay law. The heterogeneous case, in which the same lookup also mitigates the
sources of aberration on both legs, is taken up under Future work. The resin
skull is a shape-matched surrogate whose acoustic properties differ from cranial
bone, so tests on ex-vivo skulls could prove useful. Partial focusing also
trades field-of-view extent for focal gain. The forward-simulated transmit pressure
field offers a way to manage this trade-off in receive: each voxel is compounded
only from transmits that insonify it above a chosen pressure threshold, so that
low-pressure regions do not add clutter. \suppfigref{S2} tests this
transmit masking on a skull-phantom partial-focus acquisition focused at 25~mm.
There is a sweet spot in the threshold, which must keep a region large enough to
compound sufficient data yet small enough to reject very-low-pressure voxels. A
$-12$~dB threshold is optimal in that case, raising the lesion CNR from 8.7~dB
(unmasked) to 9.4~dB, whereas the permissive $-20$~dB threshold (9.0~dB) retains
too much low-pressure signal and the aggressive $-6$~dB threshold (8.4~dB)
discards useful data. The best threshold depends on the focus location, which
sets where the high-pressure region falls in the field of view.

A further limitation is the validity of the transmit-TOF lookup itself, which
treats the arrival time at each voxel as a single well-defined number,
extracted as the envelope peak of the first coherent wavefront
(\eqnref{eq:tof-extract}). This is valid whenever the transmitted
energy reaches the voxel as one compact ballistic packet, as it does in a
homogeneous or weakly heterogeneous medium. The wave follows a direct path,
the pulse keeps its shape, and its envelope has a single unambiguous maximum.
Every reconstruction shown here is in this regime, which is why the envelope
peak is unambiguous and the simulated $T(\mathbf{r})$ is a single well-defined
arrival time. Through bone this no longer holds. The skull
reverberates, scatters, and mode-converts the transmit pulse, so the field
arriving at a voxel is not a single packet but a stretched, multi-peaked coda
in which a weak direct arrival is followed by stronger non-ballistic energy.
The envelope peak then no longer marks the direct path, the first and peak
arrivals can separate by more than a pulse length, and no single scalar
captures the transmit field. This is a deeper obstacle than the weak-scattering
limit of one-way ASM: even a full-wave transmit simulation through bone would
still have to decide which arrival the beamformer aligns to, and the
envelope-peak rule of \eqnref{eq:tof-extract} need not be the right one.
It is also where a wavefield-correlation beamformer, which keeps the full
complex coda rather than collapsing it to one arrival time, has the advantage,
and where the scalar-TOF reduction proposed here reaches its limit. One route
to restore a well-defined arrival is to deconvolve the skull transfer function
from the field before peak extraction, compressing the reverberant coda back
toward its ballistic component. Predictive deconvolution suppresses this kind
of short-period layer reverberation in seismic and ultrasonic
data~\cite{Chang2008-PredictiveDeconv}, and model-based schemes that estimate
the skull response from pulse-echo data and deconvolve it have been
demonstrated for transcranial optoacoustic
microscopy~\cite{Estrada2018-VirtualCraniotomy}. Such a correction needs a
skull estimate, the same skull-aware $c(\mathbf{r})$ identified above, and it
sharpens rather than separates genuinely overlapping arrivals, so deep
multipath remains the regime where a wavefield-correlation beamformer is
preferable.

\paragraph{Future work} The partially focused scheme demonstrated here is
deliberately simple and carries little diffractive structure. More elaborate
transmits that exploit the full generality of the simulated TOF are a natural
next step. For example, a wavefront optimized to arrive normal to the skull
surface across the whole aperture could serve as an application-specific optimum
for transcranial imaging. Only one array was used here (the Vermon $32 \times
32$ matrix), but the simulation is transducer-agnostic, so the framework could
be extended to other geometries, including linear arrays, row-column arrays,
CMUTs, and sparse arrays~\cite{McCall2024-SparseArray}.

The most direct extension of the present framework is to enter the skull into
the medium model $c(\mathbf{r})$ on both legs. Our angular spectrum
implementation already accepts a heterogeneous $c(\mathbf{r})$, so the transmit
TOF can be computed directly through the skull, and the receive leg can be
replaced by a per-element eikonal first-arrival field
$T_{rx}(\mathbf{r}, \mathbf{r}_i)$ through the same medium, as illustrated in
the bottom right panel of \figref{fig:tof-beamforming}. Both are already implemented in our
pipeline. By acoustic reciprocity an aberrator that distorts the transmit
wavefront distorts the
receive wavefront equally, so a skull-aware $c(\mathbf{r})$ would correct both
legs, at the cost of one ASM propagation per transmit on transmit and one eikonal
solve per receive element. Whether that cost is warranted is regime-dependent.
For the mouse skull and the modest steering used here the transmit leg
dominates the coherent loss, but a thicker or more strongly aberrating skull
would require the same treatment on receive.

\section{Conclusions}

We presented a DAS beamforming framework for non-invasive 4D transcranial
power Doppler imaging in which the emission-specific transmit TOF is replaced by a
lookup into a forward-simulated field $T(\mathbf{r})$, instantiated here with a
one-way angular-spectrum simulator on GPU. The framework reconstructs arbitrary
transmit patterns under a single DAS expression and decouples the choice of transmit
from the availability of a closed-form delay law. On a uniform agar phantom,
plane-wave compounding gives the most uniform speckle and a focused transmit is
marginally highest in lesion CNR (about 1~dB), so plane wave remains a robust
default in a uniform medium. Through a resin-printed mouse skull, partial-focus
compounding, whose wavefront better conforms to the local skull geometry,
delivers more coherent pressure into the imaging region and improves lesion CNR
by 4.85~dB. The same transmit shows better-defined vasculature non-invasively in
power Doppler in a single live mouse (about +2 to 2.5~dB on vessel profiles).
A simple ASM-based instantiation is sufficient to recover the partial-focus image-quality
improvement through the skull, supporting arbitrary-wave compounding as a
practical route to non-invasive 4D transcranial functional ultrasound imaging.

\section*{Acknowledgments}

This work was supported by the National Institutes of Health under grants
R01-EB036295 and R01-EB037345, and by the Raynor Cerebellum Project.

Anthropic Claude (Claude Sonnet 4.6 and Claude Opus 4.6, 4.7, 4.8, and 5) was
used as a coding and writing assistant throughout this work. In the software,
it was used to develop and modify the Verasonics transmit sequences used for
the acquisitions, the beamforming pipeline, the angular spectrum scripts that
produce $T^{(n)}(\mathbf{r})$, and the analysis and figure-generation scripts
that compute the reported CNR and SNR values and render the figures. The
simulator, the beamformer, and the acquisition sequences on which that work
builds were originally written by the authors. In the manuscript, it was used
for copyediting and language polishing of author-written prose, for drafting
the figure captions from panel content specified by the authors, for
restructuring the LaTeX source, and for drafting bibliography entries for
references selected by the authors. No experimental data was generated by the
AI system, and every reported value was computed from the measured
acquisitions. The authors reviewed and verified all AI-assisted text, code,
and bibliography entries, and take full responsibility for the content of the
article and for the results it reports.

\section*{Author Contributions}

G.F.P. developed the original angular spectrum simulator and GPU beamformer,
and F.S. the original imaging sequences and multi-system scanner
configuration. H.B. and G.F.P. conceived the unified time-of-flight
formulation. H.B. extended the simulator to produce the transmit
time-of-flight field $T^{(n)}(\mathbf{r})$ and the GPU beamformer to
reconstruct from it, adapted the imaging sequences for the higher pulse
repetition frequency and the arbitrary-wave transmits used here, performed the
phantom and in vivo experiments, analyzed the data, and wrote the manuscript.
R.M.J.-S. supported the animal preparation and the in vivo acquisitions.
P.A.D. and G.F.P. supervised the work and acquired funding. All authors
reviewed and approved the final manuscript.

\section*{Conflict of Interest Disclosure}

Hatim Belgharbi and Gianmarco F. Pinton are inventors on a pending patent
application related to the methods described in this work. Paul A. Dayton and
Gianmarco F. Pinton are inventors on pending patents describing technologies for
super-resolution imaging.

\makeatletter
\def\@textbottom{\vskip\z@\@plus 1fill}
\makeatother

\begin{IEEEbiography}[{\includegraphics[width=1in,height=1.25in,clip,keepaspectratio]{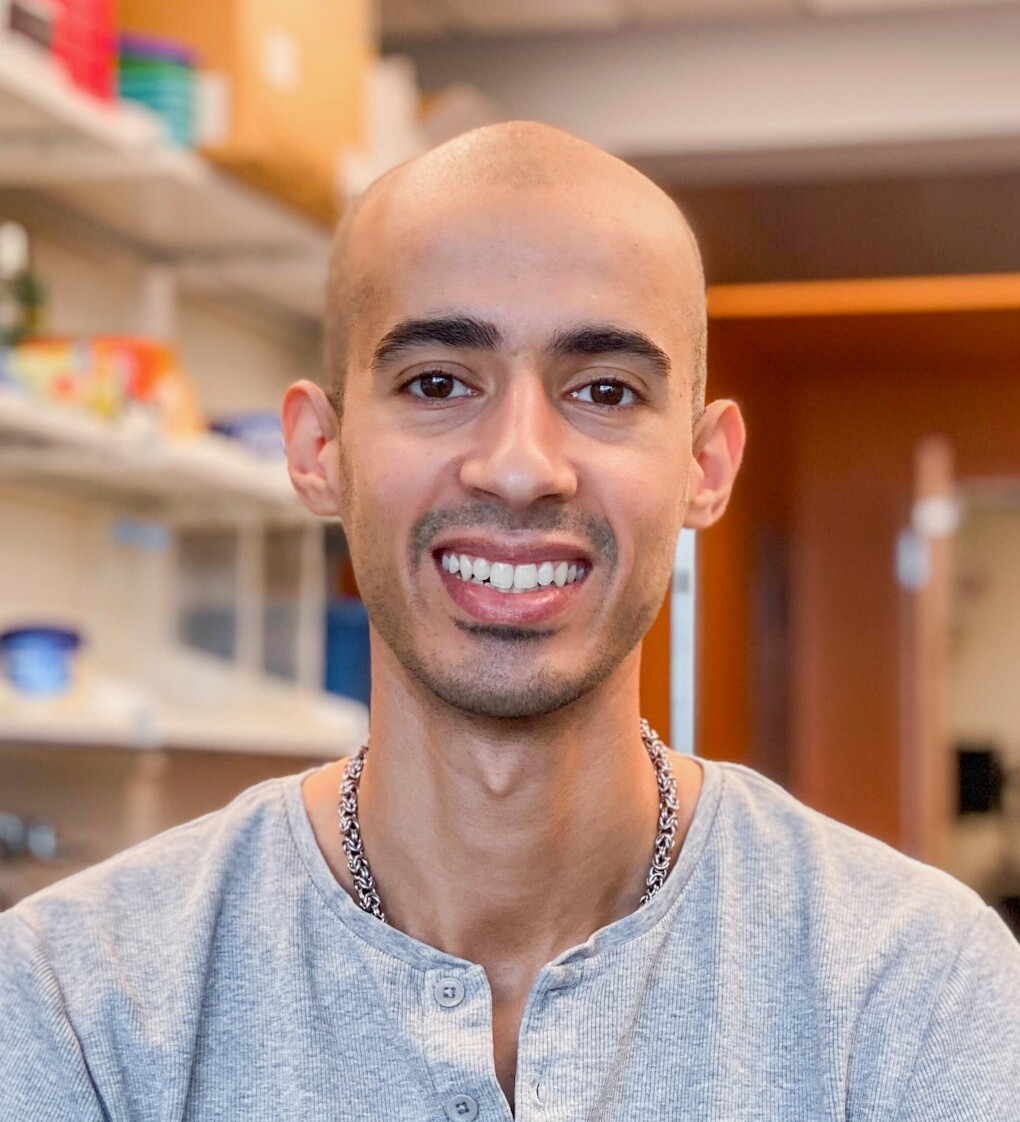}}]{Hatim Belgharbi}
(Member, IEEE) was born in Casablanca, Morocco, in 1994. He received the
B.Eng. and M.Sc. degrees in biomedical engineering from Polytechnique
Montr\'eal, Montreal, QC, Canada, in 2019 and 2021, respectively.

He is currently pursuing the Ph.D. degree with the Pinton and Dayton
Laboratories, Lampe Joint Department of Biomedical Engineering, University
of North Carolina at Chapel Hill, Chapel Hill, NC, USA, and North Carolina
State University, Raleigh, NC, USA. His research interests include
three-dimensional functional ultrasound imaging and three-dimensional
ultrasound localization microscopy, and their translation to clinical
settings, with a focus on transcranial applications.
\end{IEEEbiography}

\begin{IEEEbiography}[{\includegraphics[width=1in,height=1.25in,clip,keepaspectratio]{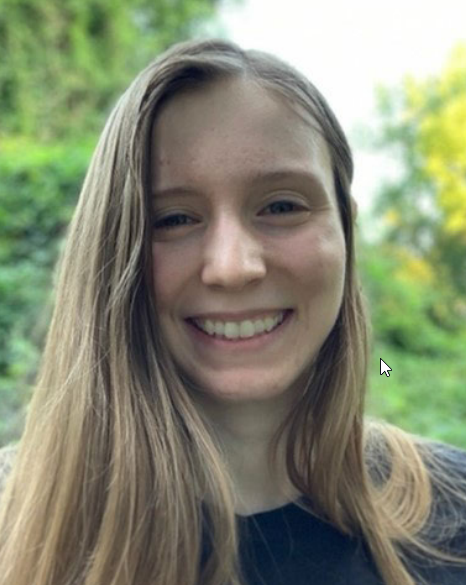}}]{Rebecca M. Jones-Sinnott}
received the B.E. degree in biomedical engineering from Vanderbilt
University, Nashville, TN, USA, in 2019.

She is currently a postdoctoral research fellow with the Lampe Joint Department of
Biomedical Engineering, University of North Carolina at Chapel Hill, Chapel
Hill, NC, USA, and North Carolina State University, Raleigh, NC, USA. Her
research interests include using non-invasive transcranial volumetric
ultrasound for functional imaging, super-resolution, and neuromodulation.
\end{IEEEbiography}

\begin{IEEEbiography}[{\includegraphics[width=1in,height=1.25in,clip,keepaspectratio]{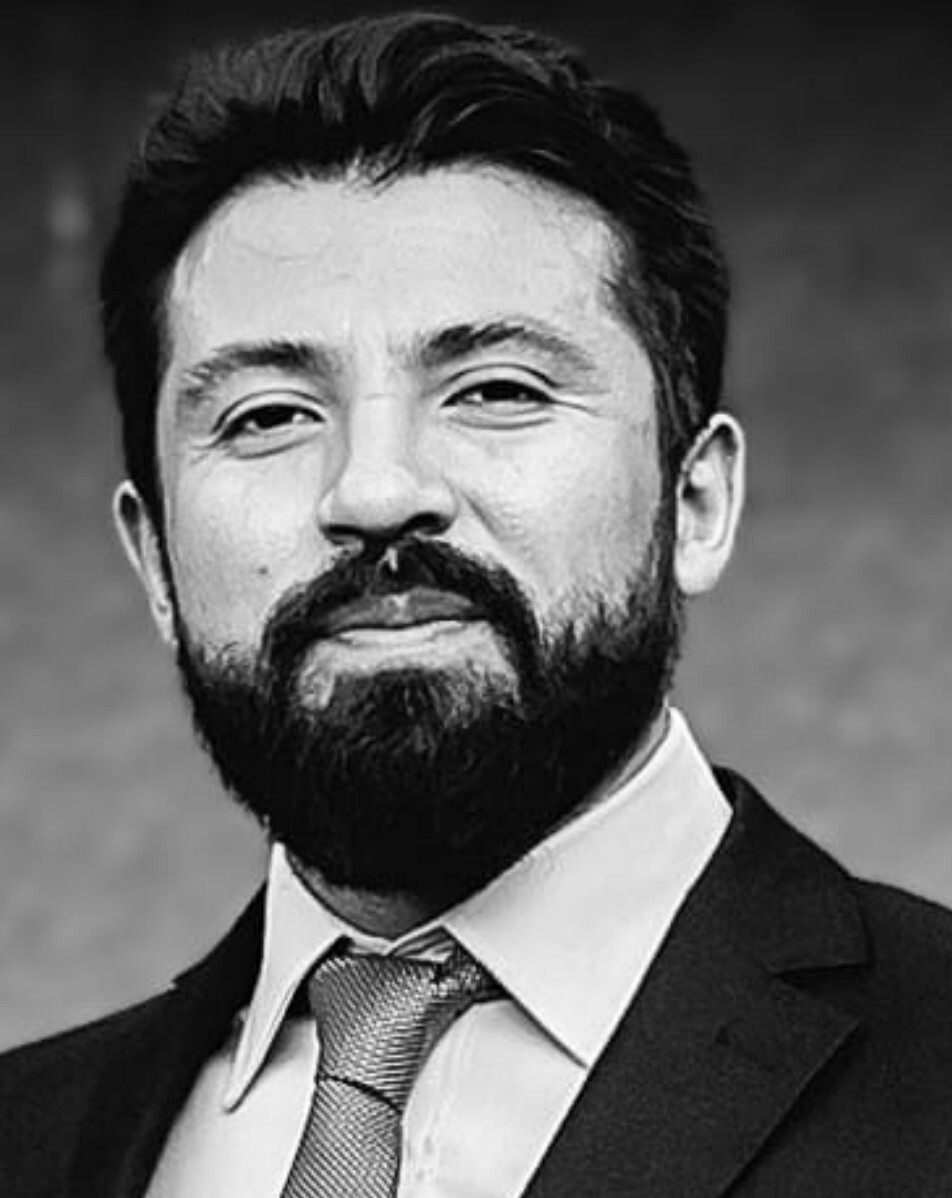}}]{Francisco Santibanez}
was born in Melipilla, Metropolitan Region, Chile, in 1983. He received the
B.S. degree in applied physics and the Ph.D. degree in physics from the
Universidad de Santiago de Chile, Santiago, Chile, in 2006 and 2010,
respectively. His Ph.D. research was focused on the propagation of nonlinear
waves in complex materials.

From 2010 to 2013, he was a postdoctoral research fellow with the
Non-Linear Physics Laboratory, Physics Department, Universidad de Santiago.
From 2013 to 2017, he was an Associate Professor with the Physics Institute,
Pontificia Universidad Cat\'olica de Valpara\'iso, Valpara\'iso, Chile.
Since 2018, he has been a Research Assistant Professor with the Joint
Department of Biomedical Engineering, University of North Carolina at Chapel
Hill, Chapel Hill, NC, USA. His research interests include nonlinear
physics, experimental mechanics, wave physics, biological systems, and
super-resolution ultrasound imaging.
\end{IEEEbiography}

\begin{IEEEbiography}[{\includegraphics[width=1in,height=1.25in,clip,keepaspectratio]{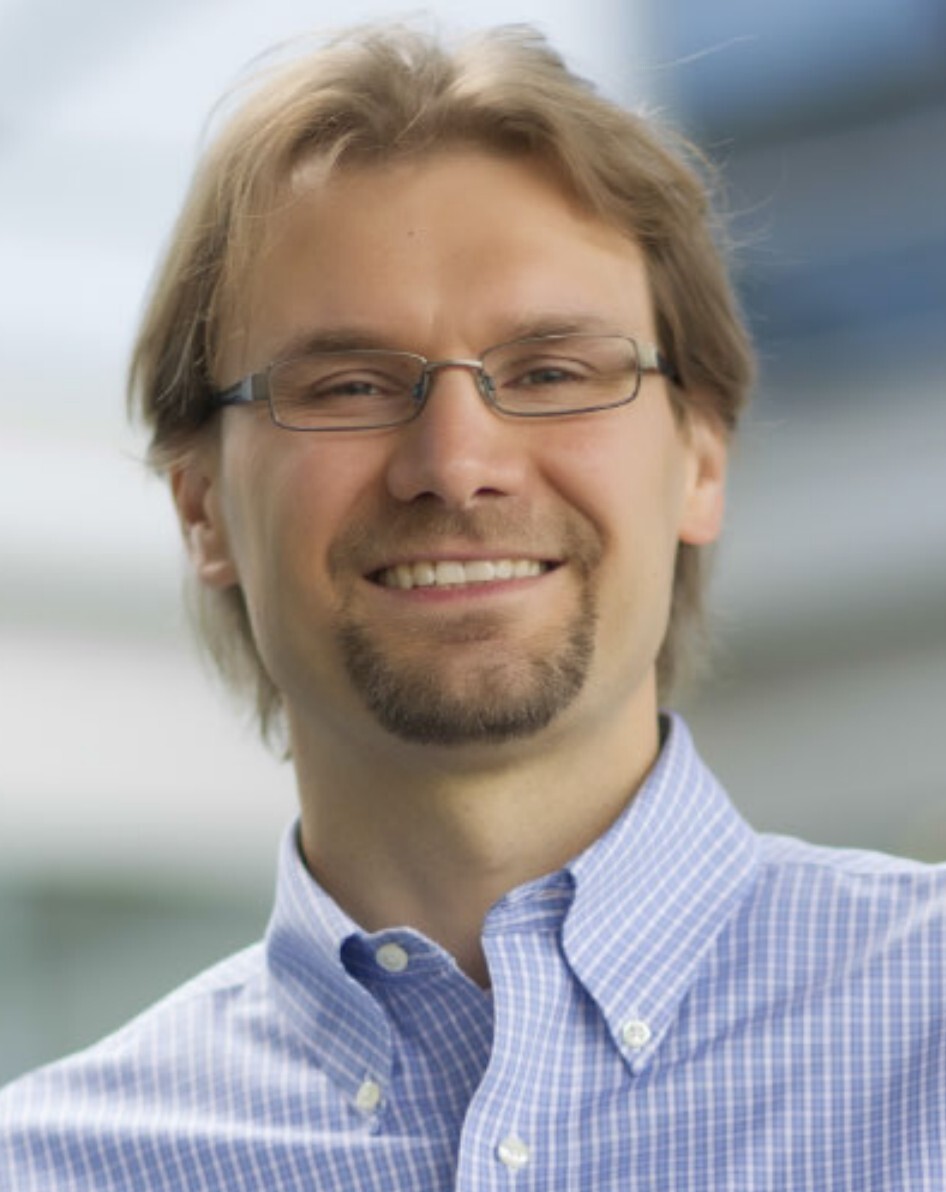}}]{Paul A. Dayton}
(Fellow, IEEE) received the B.S. degree in physics from Villanova
University, Villanova, PA, USA, in 1995, and the M.E. degree in electrical
engineering and the Ph.D. degree in biomedical engineering from the
University of Virginia, Charlottesville, VA, USA, in 1998 and 2001,
respectively.

He pursued postdoctoral research and was later research faculty with the
University of California at Davis, Davis, CA, USA, where much of his
training was under the mentorship of Dr. Ferrara and his initial studies
involved high-speed optical and acoustic analysis of individual contrast
agent microbubbles. In 2007, he moved to the Joint Department of Biomedical
Engineering, University of North Carolina at Chapel Hill, Chapel Hill, NC,
USA, and North Carolina State University, Raleigh, NC, USA, where he is
currently a Professor and the Department Chair. He is also the Associate
Director of Education for the Biomedical Research Imaging Center. His
research interests include ultrasound contrast imaging, ultrasound-mediated
therapies, and medical devices.

Dr. Dayton serves on the Editorial Board of the IEEE \textsc{Transactions on
Ultrasonics} and \textit{Molecular Imaging}. He was a recipient of the 2020
IEEE UFFC Carl Hellmuth Hertz Award.
\end{IEEEbiography}

\begin{IEEEbiography}[{\includegraphics[width=1in,height=1.25in,clip,keepaspectratio]{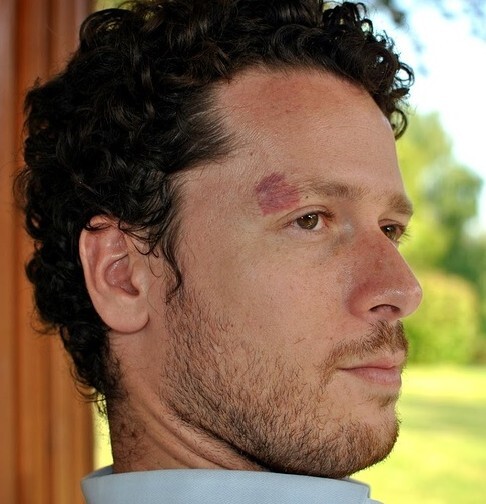}}]{Gianmarco F. Pinton}
(Member, IEEE) was born in Milan, Italy, in 1979. He received the B.S.
degree in physics, the B.S.E. degree in biomedical engineering, the M.S.
degree in mathematics, and the Ph.D. degree in biomedical engineering from
Duke University, Durham, NC, USA, in 2001 and 2007. His Ph.D. research was
focused on nonlinear acoustic simulations and harmonic ultrasound imaging.

From 2008 to 2011, he was a Postdoctoral Associate with the Institut
Langevin, \'Ecole Sup\'erieure de Physique et Chimie Industrielles, Paris,
France, where he worked on focused ultrasound therapy of the brain. From
2011 to 2014, he was a CNRS Research Scientist with the Institut d'Alembert,
Paris, and Sorbonne Universit\'es, Paris. He is currently a
Professor with the Joint Department of Biomedical Engineering, University of
North Carolina at Chapel Hill, Chapel Hill, NC, USA, and North Carolina
State University, Raleigh, NC, USA. His research interests include shear
shock wave propagation in the brain, ultrasound simulations, and
super-resolution ultrasound imaging.
\end{IEEEbiography}

\end{document}